\documentclass[a4paper,11pt]{article}
\usepackage{jheppub}

\usepackage{mathrsfs}

\renewcommand{\afterTocRuleSpace}{\clearpage}

\newcommand{\be}{\begin{equation}}
\newcommand{\ee}{\end{equation}}

\numberwithin{equation}{section}
\usepackage{booktabs,changepage,microtype}
\newenvironment{statement}[1]
  {\par\smallskip
   \begin{adjustwidth}{1em}{1em}
   \normalfont\noindent\textit{#1.}\enspace}
  {\end{adjustwidth}\par\smallskip}

\title{Type IIB moduli space and its symmetry points from the four-graviton amplitude}
\author{Amineh Mohseni}

\affiliation{INFN, Sezione di Milano,\\
Via G. Celoria 16, 20133 Milano, Italy}

\emailAdd{Amineh.Mohseni@mi.infn.it}

\hypersetup{pdftitle={Type IIB moduli space and its symmetry points from the four-graviton amplitude},
  pdfauthor={Amineh Mohseni},
  pdfsubject={Determining the axio-dilaton from the four-graviton amplitude}}

\abstract{
We show that the \(R^4\) and \(D^6R^4\) coefficients of the
ten-dimensional type IIB four-graviton amplitude determine the vacuum
axio-dilaton up to modular duality and axion reflection. In the right
half of the fundamental domain, fixing the \(R^4\) coefficient
\(\mathcal F_0\) above its minimum selects a single curve of vacua.
The \(D^6R^4\) coefficient \(\mathcal F_6\) increases strictly with
the axion along this curve. Modular symmetry forces both coefficients
to be stationary at the elliptic points \(i\) and \(\omega=e^{2\pi i/3}\).
We prove that, up to duality, these are the only critical points of
\(\mathcal F_6\), with a nondegenerate saddle at \(i\) and a
nondegenerate global minimum at \(\omega\). In the \((Q,\mathcal F_0)\)
plane, with \(Q=\mathcal F_6/\mathcal F_0^2\), the two boundary curves
of the allowed region meet tangentially at the image of \(\omega\),
and the upper boundary has a corner at the image of \(i\). Near the weak-coupling cusp, we compute the exponentially small width
of this region, which first appears at one-instanton order.
}

\begin{document}
\maketitle

\section{Introduction}
\label{sec:setup}

The maximally supersymmetric Minkowski vacua of ten-dimensional type IIB
string theory are parametrized by the axio-dilaton
\(\tau=x+iy=C_0+i e^{-\phi}\), up to \(SL(2,\mathbb Z)\) duality
\cite{Schwarz}. Here \(C_0\) is the Ramond--Ramond axion and
\(g_s=e^\phi=1/y\) is the string coupling. The axio-dilaton has no scalar
potential in ten-dimensional type IIB theory. The four-graviton amplitude
at fixed Einstein-frame momenta and polarizations nevertheless depends on
its vacuum value. We show that its \(R^4\) and \(D^6R^4\) coefficients
together determine \(\tau\) up to modular duality and axion reflection. We determine the allowed region for the two
couplings and use it to bound the imaginary part of the four-graviton
amplitude at order \(D^8R^4\).

At the elliptic points, an unbroken subgroup of the exact duality
constrains how the four-graviton amplitude responds to displacements
in moduli space, even though neither point admits a weakly coupled
duality frame. We show that the only critical points of the \(D^6R^4\) coefficient are the modular
images of \(i\), a nondegenerate saddle, and \(\omega=e^{2\pi i/3}\),
a nondegenerate global minimum. The same classification holds
for the sum of the protected local corrections to the normalized
amplitude through \(D^6R^4\) at fixed kinematics in the physical
\(s\)-channel. At both points, scalar selection rules imply that the
amplitude with four gravitons and one axio-dilaton scalar vanishes
for all allowed momenta. 

We denote by \(\mathcal F_{2k}\) the coefficient of a \(D^{2k}R^4\)
interaction in the low-energy four-graviton amplitude. The \(R^4\)
coefficient \(\mathcal F_0\) \cite{GG,GS} and the \(D^4R^4\)
coefficient \(\mathcal F_4\) \cite{GKV} are proportional to
nonholomorphic Eisenstein series. Both attain their global minima at
\(\omega\) \cite{Rankin} and have a saddle at \(i\) \cite{Montgomery}.
The type IIB minimum \(\mathcal F_0(\omega)\) lies below its type IIA
counterpart and above the lower bound estimated by the ten-dimensional
S-matrix bootstrap \cite{Bootstrap}.

The \(D^6R^4\) coupling obeys an inhomogeneous Laplace equation sourced
by \(\mathcal F_0^2\). This equation was obtained from the two-loop
four-graviton amplitude of eleven-dimensional supergravity compactified
on a two-torus \cite{GV}. It also follows from ten-dimensional
supersymmetry together with tree-level and one-loop string data
\cite{WY}. The physical solution is known explicitly as a Fourier
series in the axion \cite{GMV}. Assuming simplicity of the even Maass
cusp spectrum, modular unfolding also determines the higher Fourier
modes from the complete zeroth and first modes \cite{AM}.

The elliptic points \(i\) and \(\omega\) are fixed by modular
transformations that act locally as rotations of order two and three,
respectively. Every smooth modular-invariant four-graviton coupling is
therefore stationary at both points. Symmetry also constrains the directional curvatures of the coupling,
which measure its quadratic response to displacements of the vacuum
axio-dilaton. In type IIB theory, the axion
reflection generated by \((-1)^{F_L}\) leaves the dilaton and graviton
invariant \cite{TachikawaYonekura}, so the four-graviton couplings are
even in the axion. At \(i\), this reflection forbids a mixed
axion--dilaton term at quadratic order, but the curvatures along the
two directions can differ. At \(\omega\), the order-three rotation
requires the curvature to be the same in every direction.

We use the modular equation and the weak-coupling asymptotics to
classify the critical points of the ten-dimensional \(D^6R^4\)
coupling \(\mathcal F_6\). The source term \(\mathcal F_0^2\) leads
us to consider the ratio \(Q=\mathcal F_6/\mathcal F_0^2\), whose
tree-level value is \(1/6\). We prove that \(2/21<Q<1/6\) at every
finite \(\tau\). The upper bound uses a gradient inequality for
nonholomorphic Eisenstein series \cite{MV}, and the lower bound
implies \(\Delta\mathcal F_6>0\). Axion reflection allows us to
restrict to the right half of the standard fundamental domain, where
\(0\le x\le\tfrac12\). At fixed \(y\), \(\mathcal F_6\) decreases
strictly with the axion in the interior. Its \(y\)-derivative is
positive throughout the half-domain except at the two elliptic points,
which excludes any other critical point. At \(i\), an axion displacement
lowers \(\mathcal F_6\) and a dilaton displacement raises it, both to
quadratic order. At \(\omega\), the curvature is positive in every
direction.

Fixing \(\mathcal F_0\) above its minimum selects a single curve in
the half-domain. We show that \(\mathcal F_6\) increases strictly
with the axion \(x\) along this curve. This follows from the positivity
of the Jacobian of \((\mathcal F_6,\mathcal F_0)\) with respect to
\((x,y)\) in the interior of the half-domain. Each allowed pair
\((\mathcal F_0,\mathcal F_6)\) therefore determines a unique point
in the half-domain. The inverse map is smooth in the interior of the
allowed region and extends continuously to its boundary. We also show
that, at fixed axion, \(Q\) decreases strictly as \(g_s\) increases,
so each allowed value of \(Q\) determines the string coupling on that
line.

As \(\mathcal F_0\) varies, the images of the two endpoints of its
level curve trace the boundaries of the allowed region in the
\((Q,\mathcal F_0)\) plane. The sharp range of the ratio is
\(Q(\omega)\le Q<1/6\), with the minimum attained precisely on the
modular orbit of \(\omega\). The two boundaries meet tangentially at
the image of \(\omega\), and the upper boundary has a corner at the
image of \(i\). In perturbation theory, both couplings depend only
on the dilaton and trace a single curve. At weak coupling, the first
axion harmonic gives the region an exponentially small width, which
we compute both at fixed \(\mathcal F_0\) and at fixed \(Q\). The approach of \(Q\) to \(1/6\) also tells us how light the
fundamental-string oscillator tower becomes in Planck units.

At fixed Einstein-frame momenta in the physical \(s\)-channel, the
imaginary part of the normalized amplitude at order \(D^8R^4\) is
proportional to \(\mathcal F_0\) \cite{Agmon}. Its smallest and
largest values at fixed \(Q\) therefore follow from the corresponding
bounds on \(\mathcal F_0\). For the real local \(D^8R^4\) coefficient
at fixed subtraction scale, we construct modular-invariant deformations
that independently vary the axion and dilaton curvatures at \(i\) and
the common curvature at \(\omega\). They preserve the coefficient's
values at both points, its full perturbative expansion, and all terms
of leading exponential order in each nonzero Fourier mode. We also identify the local coefficients in the four-graviton,
two-scalar amplitudes at \(i\) and \(\omega\) that would fix these
three curvatures at the same subtraction scale.

This paper is organized as follows. Section~\ref{sec:preliminaries}
introduces the four-graviton couplings and their symmetries.
Section~\ref{sec:protected} classifies the critical points of
\(\mathcal F_6\). Section~\ref{sec:determining-axio-dilaton}
characterizes the allowed region in coupling space and shows how
\(\mathcal F_0\) and \(\mathcal F_6\) determine the axio-dilaton up
to modular duality and axion reflection. Section~\ref{sec:response}
examines how the four-graviton couplings vary near the symmetry points
and derives the selection rules for amplitudes with external scalars.
We conclude in Section~\ref{sec:conclusion}.
Appendices~\ref{sec:verification}--\ref{app:unprotected-data} cover
Fourier estimates for the allowed region, the monotonicity and cusp
asymptotics of \(Q\), and modular deformations of the local \(D^8R^4\) coupling.

\section{Modular symmetry and four-graviton couplings}
\label{sec:preliminaries}

The low-energy four-graviton couplings are functions on the
axio-dilaton moduli space. We describe this space, fix the normalization
of the protected couplings, and derive the constraints that \(SL(2,\mathbb Z)\) duality
and axion reflection impose on them near the elliptic points.

\subsection{The axio-dilaton moduli space}
\label{sec:domain}

The type IIB axio-dilaton takes values in the upper half-plane
\(\mathbb H=\{\tau=x+iy\mid y>0\}\). The duality group
\(SL(2,\mathbb Z)\) acts on \(\tau\) by
\be
 \tau\longmapsto\frac{a\tau+b}{c\tau+d},\qquad
 a,b,c,d\in\mathbb Z,\qquad ad-bc=1 .
 \label{eq:duality-action}
\ee
The group is generated by the axion shift \(T:\tau\mapsto\tau+1\)
and the inversion \(S:\tau\mapsto-1/\tau\). Since \(-I\) acts trivially on \(\tau\), the axio-dilaton moduli space
is \(\mathcal M=\mathbb H/\mathrm{PSL}(2,\mathbb Z)\). The hyperbolic line element and the corresponding scalar Laplacian are
\be
 ds^2=\frac{dx^2+dy^2}{y^2},\qquad
 \Delta=y^2(\partial_x^2+\partial_y^2).
 \label{eq:field-metric}
\ee
The standard fundamental domain is given by \(\lvert x\rvert\le\tfrac12\)
and \(\lvert\tau\rvert\ge1\). Its lower boundary is the arc of the unit circle from
\(\omega=(-1+i\sqrt{3})/2\) to \(\omega+1\), with \(i\) at its midpoint.

The shift \(T\) identifies the two vertical edges, including the
endpoints of the arc. On the arc, \(S(\tau)=-\bar\tau\), so \(S\)
exchanges its two halves by reflection across the imaginary axis.
The two inequivalent elliptic points are \(i\), fixed by \(S\), and
\(\omega\), fixed by \(ST\). Their stabilizers in
\(\mathrm{PSL}(2,\mathbb Z)\) have orders two and three, respectively.
The cusp at \(y\to\infty\) corresponds to the weak-coupling limit
\(g_s\to0\).

The type IIB symmetry \((-1)^{F_L}\) sends \(C_0\) to \(-C_0\)
and leaves the dilaton and the Einstein-frame metric invariant
\cite{TachikawaYonekura}. The four-graviton amplitude is therefore
invariant under \(\tau\mapsto-\bar\tau\), and its low-energy
coefficients are even in \(x\). Together, axion reflection and the modular transformations act on
\(\tau\) as \(\mathrm{PGL}(2,\mathbb Z)\). Each orbit of this group
has a unique representative in the right half of the standard
fundamental domain,
\be
 0\le x\le\tfrac12,\qquad y\ge\sqrt{1-x^2}.
 \label{eq:chamber}
\ee
Here the right endpoint of the arc, \(T(\omega)=\omega+1\), represents
the order-three elliptic point of \(\mathcal M\).

Write \(R(\tau)=-\bar\tau\) for axion reflection. If \(\tau\) lies in
the interior of \eqref{eq:chamber}, then \(\tau\) and \(R(\tau)\) lie
in opposite halves of the standard fundamental domain. They therefore
represent distinct points of \(\mathcal M\), but axion reflection gives
them the same four-graviton couplings. On the boundary, the two points
are modularly equivalent since \(R(\tau)=\tau\) on \(x=0\),
\(R(\tau)=\tau-1\) on \(x=\tfrac12\), and \(R(\tau)=-1/\tau\) on
the unit arc. The reflections across these three edges are \(R\),
\(TR\), and \(SR\), respectively. Each reverses the normal direction
and preserves the couplings, so the normal derivative of any smooth
four-graviton coupling vanishes along each edge.

\subsection{The low-energy four-graviton amplitude}
\label{sec:conventions}

We normalize the type IIB four-graviton amplitude by its tree-level
supergravity value, \(M=\mathcal A/\mathcal A_{\rm SUGRA}\)
\cite{Agmon}. We express the Mandelstam invariants in ten-dimensional
Planck units, \((S,T,U)=\ell_P^2(s,t,u)\), and hold them fixed when
comparing vacua. In terms of the string length \(\sqrt{\alpha'}\),
our convention is \(\ell_P^2=\sqrt{g_s}\,\alpha'\) \cite{AM}.
The first three protected interactions, \(R^4\), \(D^4R^4\), and
\(D^6R^4\), enter the low-energy expansion as
\be
 M=1+STU\left[\mathcal F_0(\tau)+\sigma_2\mathcal F_4(\tau)
             +\sigma_3\mathcal F_6(\tau)\right]+\cdots ,
 \label{eq:amplitude}
\ee
where \(\sigma_j=S^j+T^j+U^j\). The overall factor \(STU\) comes
from dividing out the supergravity pole factor \(1/(STU)\).
Since \(S+T+U=0\), there is no independent local \(D^2R^4\) term
at four points. The ellipsis includes higher-derivative local terms
and nonanalytic contributions from massless intermediate states.

The exact \(R^4\) and \(D^4R^4\) couplings are both proportional to
nonholomorphic Eisenstein series \cite{GG,GS,GKV}. For \(\nu>1\),
the Eisenstein series has the absolutely convergent representation
\be
 \mathbb E_{\nu}(\tau)
 =\sum_{(m,n)\in\mathbb Z^2\setminus\{(0,0)\}}
   \frac{y^\nu}{|m+n\tau|^{2\nu}} .
 \label{eq:eisenstein-definition}
\ee
A modular transformation relabels the integer pairs and thus leaves
the sum invariant. In the weak-coupling limit \(y\to\infty\), the
leading contribution comes from the terms with \(n=0\), whose sum is
\(y^\nu\sum_{m\ne0}|m|^{-2\nu}=2\zeta(2\nu)y^\nu\).
The alternative normalization with leading term \(y^\nu\) is
\be
 E_\nu(\tau)
 =\frac{\mathbb E_\nu(\tau)}{2\zeta(2\nu)}
 =\frac12\sum_{\substack{(m,n)\in\mathbb Z^2\\ \gcd(m,n)=1}}
   \frac{y^\nu}{|m+n\tau|^{2\nu}} .
 \label{eq:eisenstein-normalized}
\ee
The positive multiples of each coprime pair give the factor
\(\sum_{k\ge1}k^{-2\nu}=\zeta(2\nu)\) in the full sum. The factor
\(1/2\) counts \((m,n)\) and \((-m,-n)\) only once in the coprime sum.

In the amplitude conventions of \eqref{eq:amplitude}, the two
couplings are
\be
 \mathcal F_0(\tau)=\frac{\mathbb E_{3/2}(\tau)}{64},\qquad
 \mathcal F_4(\tau)=\frac{\mathbb E_{5/2}(\tau)}{2048}.
 \label{eq:lower-couplings}
\ee
The low-energy expansion of the four-graviton sphere amplitude gives
the tree-level relation
\(\mathcal F_6^{\rm tree}=\tfrac16(\mathcal F_0^{\rm tree})^2\)
\cite{GV}. The inhomogeneous Laplace equation for the exact coupling
\(\mathcal F_6\) also has a source proportional to \(\mathcal F_0^2\)
\cite{GV,WY}. We therefore consider the ratio
\be
 Q(\tau)\equiv\frac{\mathcal F_6(\tau)}{\mathcal F_0(\tau)^2}.
 \label{eq:conventions}
\ee
Every term in the Eisenstein sum for \(\mathcal F_0\) is positive,
so \(Q\) is well defined throughout moduli space. At tree level
\(Q=\tfrac16\). The one-loop amplitude \cite{GVOneLoop} gives a
negative correction of order \(g_s^2\), so \(Q\to\tfrac16\) from
below as \(g_s\to0\).

\subsection{Local constraints at the symmetry points}
\label{sec:symmetry}

Let \(G\) be a modular-invariant function smooth near \(i\) and
\(\omega\), such as a four-graviton coupling or the ratio
\(Q\). Duality preserves both the four-graviton amplitude and
the Einstein-frame invariants \(S,T,U\). Thus, at a common Einstein-frame subtraction scale, the coefficient
of each independent momentum polynomial in the local expansion is
modular invariant.

The Eisenstein-series representations in \eqref{eq:lower-couplings}
show that \(\mathcal F_0\) and \(\mathcal F_4\) are smooth on the
upper half-plane. The equation \((\Delta-12)\mathcal F_6=-\mathcal F_0^2\) has a smooth
source, so elliptic regularity implies that \(\mathcal F_6\) is smooth
there as well. Since \(\mathcal F_0>0\), \(Q\) is also smooth.

\paragraph*{Stationarity and the local expansion.}
Differentiating \(G(\gamma\tau)=G(\tau)\) with respect to \(\tau\)
gives the weight-two transformation law
\((\partial_\tau G)(\gamma\tau)=(c\tau+d)^2(\partial_\tau G)(\tau)\).
At \(i\) and \(\omega\), the transformations \(S\) and \(ST\) therefore give
\be
 (\partial_\tau G)(i)=-(\partial_\tau G)(i),\qquad
 (\partial_\tau G)(\omega)=e^{2\pi i/3}\,(\partial_\tau G)(\omega),
\ee
and the conjugate phases act on \(\partial_{\bar\tau}G\). Neither phase
is unity, so
\be
 (\partial_\tau G)(p)=(\partial_{\bar\tau}G)(p)=0,\qquad p=i,\omega .
 \label{eq:stationarity}
\ee
Modular invariance alone does not determine whether \(G\) has critical
points outside the modular orbits of \(i\) and \(\omega\).

The same symmetries constrain the Taylor expansion of \(G\) at
every order. For either elliptic point \(p\), the coordinate
\(w=(\tau-p)/(\tau-\bar p)\) maps the upper half-plane onto the unit
disk, with \(w=0\) at \(\tau=p\). For \(p=i\), \(S\) sends \(w\) to \(-w\). For \(p=\omega\),
\(ST\) sends \(w\) to \(e^{-2\pi i/3}w\). Since \(\bar w\)
transforms with the conjugate phase, a monomial \(w^m\bar w^n\)
acquires the factor \((-1)^{m-n}\) at \(i\) and
\(e^{-2\pi i(m-n)/3}\) at \(\omega\). For a term
\(g_{mn}w^m\bar w^n\) in the Taylor expansion of \(G\), modular
invariance therefore requires
\be
 g_{mn}\ne 0 \quad\Longrightarrow\quad m\equiv n\pmod{d},
 \label{eq:selection}
\ee
where \(d\) is the order of the rotation fixing \(p\), with \(d=2\)
at \(i\) and \(d=3\) at \(\omega\).

At \(i\), \(m\) and \(n\) have the same parity, so only even
total degrees \(m+n\) occur. All three quadratic monomials
\(w^2\), \(w\bar w\), and \(\bar w^2\) are allowed. At \(\omega\),
\(m-n\) must be a multiple of three. The only allowed quadratic
monomial is \(w\bar w=|w|^2\). Angular dependence first becomes
possible at cubic order, through \(w^3\) and \(\bar w^3\).

\paragraph*{The Hessian at the elliptic points.}
At both symmetry points, the linear variation of \(G\) vanishes, and
its Hessian determines the quadratic response to a displacement of
the axio-dilaton. At \(i\), axion
reflection reverses \(\delta x\) and leaves \(\delta y\) fixed.
For a reflection-invariant \(G\), the mixed term
\(\delta x\,\delta y\) therefore vanishes, and the Hessian is diagonal
in the axion and dilaton directions. With \(y=1\) at \(i\), its entries
satisfy
\be
 (\partial_x\partial_y G)(i)=0,\qquad
 (\partial_x^2 G)(i)+(\partial_y^2 G)(i)=\Delta G(i).
 \label{eq:i-hessian}
\ee
For a real-valued \(G\), the point \(i\) is a nondegenerate saddle
if the axion and dilaton curvatures have opposite signs.

At \(\omega\), the quadratic term depends only on \(|w|\), so the
curvature is the same in every direction. In an orthonormal frame
for the metric \eqref{eq:field-metric}, the Hessian is therefore
proportional to the identity. Its two equal eigenvalues sum to
\(\Delta G(\omega)\), the hyperbolic Laplacian of \(G\) at
\(\omega\). Hence
\be
 (\nabla_a\nabla_b G)(\omega)
 = \tfrac12\Delta G(\omega)\,\delta_{ab}.
 \label{eq:omega-hessian}
\ee
For real \(G\), \(\omega\) is a strict local minimum if
\(\Delta G(\omega)>0\) and a strict local maximum if
\(\Delta G(\omega)<0\). If the trace vanishes, the entire
quadratic term vanishes.

For the \(D^6R^4\) coupling, the modular equation and its
weak-coupling behavior determine the signs of the curvatures at both
points, as we show in Sec.~\ref{sec:protected}.

\section{Critical points of the \texorpdfstring{\(D^6R^4\)}{D6R4} coupling}
\label{sec:protected}

We show that, up to modular transformations, the only critical points of
\(\mathcal F_6\) are a nondegenerate saddle at \(i\) and a
nondegenerate global minimum at \(\omega\). Using the Laplace
equation and the weak-coupling asymptotics, we prove that in the
interior of the half-domain \eqref{eq:chamber}, \(\mathcal F_6\)
decreases strictly with \(x\) at fixed \(y\) and increases strictly
with \(y\) at fixed \(x\).

In the normalization of \eqref{eq:amplitude}, the \(R^4\) and
\(D^6R^4\) couplings satisfy
\be
 (\Delta-\tfrac34)\mathcal F_0=0,\qquad
 (\Delta-12)\mathcal F_6=-\mathcal F_0^2.
 \label{eq:protected}
\ee
The first equation follows from supersymmetry \cite{PiolineR4,GS}.
Its unique modular-invariant solution with the prescribed tree-level
asymptotics is the Eisenstein series \(\mathcal F_0=\mathbb E_{3/2}/64\)
in \eqref{eq:lower-couplings}, originally proposed in \cite{GG}.
The second equation was first obtained from the two-loop four-graviton
amplitude of eleven-dimensional supergravity compactified on a
two-torus \cite{GV}. In the supersymmetry derivation, massless
exchange between two \(R^4\) vertices in the six-point amplitude
accounts for the quadratic source, and tree-level and one-loop
four-graviton data fix the coefficients \cite{WY}.

The equation for \(\mathcal F_6\) has a unique smooth modular-invariant
solution satisfying \(\mathcal F_6=O(y^3)\) as \(y\to\infty\) \cite{GMV}. In this limit,
\(\mathcal F_0\sim ay^{3/2}\), with \(a=\zeta(3)/32\), so the leading
term of \(\mathcal F_0^2\) is \(a^2y^3\). Since
\((12-\Delta)y^3=6y^3\), the corresponding term in \(\mathcal F_6\)
is \(a^2y^3/6\). More precisely,
\be
 \mathcal F_6=\tfrac16 a^2y^3+O(y),\qquad
 \partial_y\mathcal F_6=\tfrac12 a^2y^2+O(1),\qquad
 Q\longrightarrow\tfrac16
 \label{eq:uniform-physical-cusp}
\ee
as \(y\to\infty\), uniformly in \(x\).
Appendix~\ref{app:uniform-cusp} shows that the remainder
\(\mathcal F_6-a^2y^3/6\) is \(O(y)\) and its first derivatives are
\(O(1)\). In particular, \(\partial_x\mathcal F_6=O(1)\).

\subsection{Global bounds on \texorpdfstring{\(Q\)}{Q}}
\label{sec:modular-equation-bounds}

We prove that \(Q\) lies strictly between \(2/21\) and its weak-coupling
limit \(1/6\) throughout the upper half-plane. The lower bound, together
with \eqref{eq:protected}, gives
\(\Delta\mathcal F_6>\tfrac17\mathcal F_0^2>0\). In Sec.~\ref{sec:F6-monotonicity}, we use this positivity to show that
\(\partial_x\mathcal F_6<0\) on the unit arc for \(0<x<\tfrac12\).

For any constant \(c\), \(Q-c\) and \(\mathcal F_6-c\mathcal F_0^2\)
have the same sign because \(\mathcal F_0>0\). Set \(L=12-\Delta\), so that \(L\mathcal F_6=\mathcal F_0^2\). Using \(\Delta\mathcal F_0=\tfrac34\mathcal F_0\), we find
\be
 L(\mathcal F_0^2)=\tfrac{21}{2}\mathcal F_0^2
                  -2|\nabla\mathcal F_0|^2,
 \label{eq:L-F0-square}
\ee
where \(|\nabla\mathcal F_0|^2
=y^2[(\partial_x\mathcal F_0)^2+(\partial_y\mathcal F_0)^2]\)
is the squared gradient norm in the hyperbolic metric. It follows that
\be
 L(\mathcal F_6-c\mathcal F_0^2)
 =\bigl(1-\tfrac{21}{2}c\bigr)\mathcal F_0^2
   +2c|\nabla\mathcal F_0|^2 .
 \label{eq:general-comparison}
\ee

For the lower bound, we choose \(c=2/21\) so that the
\(\mathcal F_0^2\) term in \eqref{eq:general-comparison} vanishes.
For the upper bound, we choose \(c=1/6\) so that the leading
weak-coupling terms cancel. Indeed, by \eqref{eq:uniform-physical-cusp},
\be
 \lim_{y\to\infty}
 \frac{c\mathcal F_0(x+iy)^2-\mathcal F_6(x+iy)}{y^3}
 =a^2\left(c-\tfrac16\right).
 \label{eq:comparison-cusp}
\ee
Let \(h_-=\mathcal F_0^2(Q-\tfrac{2}{21})\) and
\(h_+=\mathcal F_0^2(\tfrac16-Q)\). Equation~\eqref{eq:general-comparison}
then gives
\begin{align}
 Lh_- &=\tfrac4{21}|\nabla\mathcal F_0|^2, \notag\\
 Lh_+ &=\tfrac13\left[\bigl(\tfrac32\mathcal F_0\bigr)^2
                     -|\nabla\mathcal F_0|^2\right].
 \label{eq:comparison-identities}
\end{align}
The first expression is nonnegative. For the second, we use the
Eisenstein-series bound \(|\nabla E_\nu|\le\nu E_\nu\), valid for
\(\nu>1\) in the hyperbolic metric \eqref{eq:field-metric}
\cite{MV}. Since \(\mathcal F_0=aE_{3/2}\) by
\eqref{eq:eisenstein-normalized} and \eqref{eq:lower-couplings},
\be
 |\nabla\mathcal F_0|
 =2y\,|\partial_\tau\mathcal F_0|
 \le\tfrac32\mathcal F_0 .
 \label{eq:eisenstein-gradient-bound}
\ee
Thus \(Lh_+\ge0\) as well.

Let \(h\) denote either \(h_-\) or \(h_+\). To apply the minimum
principle on the noncompact modular quotient, set
\(h_\epsilon=h+\epsilon\mathbb E_4\) for \(\epsilon>0\). Since
\(L\mathbb E_4=0\), we have \(Lh_\epsilon=Lh\ge0\). Moreover,
\(\mathbb E_4\) grows as \(y^4\), while \(h=O(y^3)\) uniformly in
\(x\). Thus \(h_\epsilon>0\) for sufficiently large \(y\). If
\(h_\epsilon\) were negative anywhere, it would attain a negative
minimum on a compact part of the modular quotient. This minimum
lifts to a local minimum on the upper half-plane, where
\(\Delta h_\epsilon\ge0\) and hence
\(Lh_\epsilon\le12h_\epsilon<0\), which leads to a contradiction. Letting
\(\epsilon\to0\) at fixed \(\tau\) gives \(h\ge0\).

A nonnegative function \(h\) satisfying \(Lh\ge0\) on the upper
half-plane can attain zero at an interior point only if it vanishes
identically. Since \(Q\to1/6>2/21\) at the cusp, \(h_-\) is positive
for sufficiently large \(y\). For \(h_+\), stationarity of
\(\mathcal F_0\) at \(i\) and \eqref{eq:comparison-identities} give
\(Lh_+(i)=\tfrac34\mathcal F_0(i)^2>0\). Thus neither difference
vanishes identically, and both are strictly positive. Dividing by
\(\mathcal F_0^2\) gives
\be
 \boxed{\frac{2}{21}<Q<\frac16}.
 \label{eq:strict-Q-bounds}
\ee
The lower bound and \eqref{eq:protected} then imply
\be
 \Delta\mathcal F_6=(12Q-1)\mathcal F_0^2
 >\tfrac17\mathcal F_0^2>0
 \label{eq:strict-comparison}
\ee
throughout the upper half-plane.

The same lower bound gives a positive trace for the Hessian of
\(Q\) at both elliptic points. Let \(p=i\) or \(\omega\). By
\eqref{eq:stationarity}, \(\mathcal F_0\), \(\mathcal F_6\), and
\(Q\) are stationary at \(p\). Equation~\eqref{eq:L-F0-square}
therefore gives
\(\Delta(\mathcal F_0^2)(p)=\tfrac32\mathcal F_0(p)^2\).
Applying the product rule to \(\mathcal F_6=Q\mathcal F_0^2\) at
\(p\) and using \eqref{eq:protected}, we obtain
\begin{align}
 \Delta Q(p)
 &=\frac{\Delta\mathcal F_6(p)-Q(p)\,\Delta(\mathcal F_0^2)(p)}
         {\mathcal F_0(p)^2} \notag\\
 &=12Q(p)-1-\tfrac32Q(p)
  =\tfrac{21}{2}Q(p)-1>0 .
 \label{eq:elliptictrace}
\end{align}
At \(\omega\), the two Hessian eigenvalues are equal by
\eqref{eq:omega-hessian}. Each is therefore
\(\tfrac12\Delta Q(\omega)>0\), so \(Q\) has a nondegenerate local
minimum there. At \(i\), the curvature of \(Q\) in the axion direction is negative,
\(Q_{xx}(i)<0\), as follows from the Fourier bound
\eqref{eq:ratio-axion-curvature-i} in Appendix~\ref{app:localjets}. Since
\(y=1\) at \(i\), we have \(Q_{yy}(i)=\Delta Q(i)-Q_{xx}(i)>0\).
Axion reflection gives \(Q_{xy}(i)=0\), so \(i\) is a nondegenerate
saddle of \(Q\).

\subsection{Monotonicity of the \texorpdfstring{\(R^4\) and \(D^4R^4\)}{R4 and D4R4} couplings}

In this subsection, we adapt classical results on lattice theta
functions and Eisenstein series \cite{Montgomery,Betermin} to the
\(R^4\) and \(D^4R^4\) couplings on the half-domain
\eqref{eq:chamber}.
For \(j=x,y\), the source in the equation for \(\mathcal F_6\)
satisfies \(\partial_j(\mathcal F_0^2)=2\mathcal F_0\,\partial_j\mathcal F_0\).
Since \(\mathcal F_0>0\), each derivative of the source has the same
sign as \(\partial_j\mathcal F_0\). The theta integral for
\(\mathbb E_\nu\) gives the derivative signs for both \(\mathcal F_0\)
and \(\mathcal F_4\), which are positive multiples of
\(\mathbb E_{3/2}\) and \(\mathbb E_{5/2}\), respectively.

For \(t>0\), define the lattice theta function by
\be
 \Theta(t,\tau)=\sum_{m,n\in\mathbb Z} e^{-\pi t|m+n\tau|^2/y}.
\ee
The zero vector contributes one to \(\Theta(t,\tau)\). For \(\nu>1\),
we integrate each term of \(\Theta(t,\tau)-1\) against
\(t^{\nu-1}\,dt\). In the normalization of
\eqref{eq:eisenstein-definition}, this gives
\be
 \mathbb E_\nu(\tau)=\frac{\pi^\nu}{\Gamma(\nu)}
 \int_0^\infty t^{\nu-1}\bigl(\Theta(t,\tau)-1\bigr)\,dt .
 \label{eq:theta-integral}
\ee
To differentiate \eqref{eq:theta-integral} with respect to \(x\) or
\(y\), we estimate \(\partial_x\Theta\) and \(\partial_y\Theta\) as
\(t\to0^+\) and \(t\to\infty\).
For \(j=x,y\), the Gaussian sum gives exponential decay of
\(\partial_j\Theta(t,\tau)\) as \(t\to\infty\). At the other
endpoint, the inversion formula
\(\Theta(t,\tau)=t^{-1}\Theta(1/t,\tau)\) gives
\(\partial_j\Theta(t,\tau)=t^{-1}(\partial_j\Theta)(1/t,\tau)
=O(t^{-1}e^{-c/t})\) as \(t\to0^+\), for some \(c>0\).
These estimates are locally uniform in \(\tau\), so differentiating
under the integral sign gives
\be
 \partial_j\mathbb E_\nu(\tau)
 =\frac{\pi^\nu}{\Gamma(\nu)}
  \int_0^\infty t^{\nu-1}\partial_j\Theta(t,\tau)\,dt ,
 \qquad j=x,y .
 \label{eq:theta-derivative-integral}
\ee

The inequalities \(\partial_x\Theta<0\) and \(\partial_y\Theta>0\)
hold for every \(t>0\) on the respective domains specified below
\cite{Montgomery}. Integrating against the positive weight in
\eqref{eq:theta-derivative-integral} gives
\be
 \partial_x\mathbb E_\nu<0,\qquad \partial_y\mathbb E_\nu>0 .
 \label{eq:eisenstein-derivative-signs}
\ee
The bound on the \(x\)-derivative holds for \(0<x<\tfrac12\) and
\(y\ge\tfrac12\). The bound on the \(y\)-derivative holds throughout
the half-domain \eqref{eq:chamber} except at \(i\) and \(\omega+1\).
Reflection sets \(\partial_x\mathbb E_\nu=0\) on both vertical
edges. At \(i\) and \(\omega+1\), both derivatives vanish.

By \eqref{eq:lower-couplings}, the \(R^4\) coupling \(\mathcal F_0\)
and the \(D^4R^4\) coupling \(\mathcal F_4\) both decrease strictly
with the axion \(x\) at fixed \(y\) on the half-domain
\eqref{eq:chamber}. At fixed \(x\), both increase strictly with \(y\)
from the unit arc to the cusp. 

\paragraph*{The global minimum at \(\omega\).}
At fixed \(x\), \(\mathcal F_0\) is smallest on the unit arc.
It remains to determine how it varies along the arc. The reflection \(\tau\mapsto1/\bar\tau\) fixes the unit arc pointwise. For
\(\tau=re^{i\theta}\), invariance under this transformation gives
\(\mathcal F_0(re^{i\theta})=\mathcal F_0(r^{-1}e^{i\theta})\).
Differentiating at \(r=1\) gives
\(\partial_r\mathcal F_0=-\partial_r\mathcal F_0\), so the radial
derivative vanishes. Equivalently,
\(x\partial_x\mathcal F_0+y\partial_y\mathcal F_0=0\) on the arc. Writing \(y(x)=\sqrt{1-x^2}\) and using \(y'(x)=-x/y\), we
obtain on the open arc
\be
 \frac{d}{dx}\mathcal F_0\bigl(x+i y(x)\bigr)
 =\partial_x\mathcal F_0-\frac{x}{y}\partial_y\mathcal F_0
 =\frac{1}{y^2}\partial_x\mathcal F_0<0 .
 \label{eq:unit-arc-derivative}
\ee
Thus \(\mathcal F_0\) decreases strictly along the unit arc from
\(i\) to \(\omega+1\). Since it increases with \(y\) at fixed \(x\),
\(\omega+1\) is its unique minimizer in the half-domain. Axion
reflection takes this point to the modularly equivalent point
\(\omega\), so the global minimizers form a single modular orbit.
The derivative signs for \(\mathcal F_4\) give the same minimizing orbit.

\paragraph*{The saddle at \(i\).}
The monotonicity established above shows that \(i\) is a saddle
for both \(\mathcal F_0\) and \(\mathcal F_4\). To prove that the
saddle is nondegenerate, we first determine the axion curvature.
At \(y=1\), Poisson resummation over \(m\) gives
\be
  \Theta(t,x+i)
  =\frac{1}{\sqrt t}\sum_{k,n\in\mathbb Z}
    e^{-\pi(k^2/t+n^2t)}\cos(2\pi knx).
\ee
Differentiating twice with respect to \(x\) and setting \(x=0\) gives
\be
  \partial_x^2\Theta(t,i)
  =-\frac{4\pi^2}{\sqrt t}\sum_{k,n\in\mathbb Z}
    k^2n^2\,e^{-\pi(k^2/t+n^2t)}<0 .
\ee
For arbitrary \(x\), differentiating the cosine series twice and using
\(\lvert\cos(2\pi knx)\rvert\le1\) gives the uniform bound
\be
 \left|\partial_x^2\Theta(t,x+i)\right|
 \le \frac{4\pi^2}{\sqrt t}
 \left(\sum_{n\in\mathbb Z} n^2 e^{-\pi t n^2}\right)
 \left(\sum_{k\in\mathbb Z} k^2 e^{-\pi k^2/t}\right).
\ee
As \(t\to\infty\), the first sum is \(O(e^{-\pi t})\), and comparison
with a Gaussian integral gives \(O(t^{3/2})\) for the second.
Thus \(\partial_x^2\Theta(t,x+i)=O(t e^{-\pi t})\). By theta
inversion it is \(O(t^{-2}e^{-\pi/t})\) as \(t\to0^+\).
These bounds justify twice differentiating \eqref{eq:theta-integral}
under the integral sign.

Since \(\partial_x^2\Theta(t,i)<0\) for every \(t>0\), the positive
weight in \eqref{eq:theta-integral} gives
\(\partial_x^2\mathbb E_\nu(i)<0\) for every \(\nu>1\).
At \(i\), where \(y=1\), the Eisenstein eigenvalue equation gives
\(\partial_y^2\mathbb E_\nu(i)=\nu(\nu-1)\mathbb E_\nu(i)
-\partial_x^2\mathbb E_\nu(i)>0\). Since the Hessian at \(i\) is diagonal by \eqref{eq:i-hessian},
these two curvatures are its eigenvalues. Taking \(\nu=3/2\) and \(5/2\), we conclude that \(i\) is a
nondegenerate saddle of both \(\mathcal F_0\) and \(\mathcal F_4\).

\subsection{Monotonicity and critical points of the \texorpdfstring{\(D^6R^4\)}{D6R4} coupling}
\label{sec:F6-monotonicity}

We determine the signs of the first derivatives of \(\mathcal F_6\)
on the half-domain \eqref{eq:chamber} and show that its only critical
points there are \(i\) and \(\omega+1\).
We first prove that \(\partial_x\mathcal F_6<0\) in the interior and
on the open unit arc. Reflection across the arc then gives
\(\partial_y\mathcal F_6>0\) there. Using the equation for
\(\partial_y\mathcal F_6\) and its weak-coupling asymptotics, we
extend this inequality to the interior and both open vertical edges.

\paragraph*{Boundary conditions for the axion derivative.}
Let \(X_6=-\partial_x\mathcal F_6\), with \(y\) held fixed.
Since \(\partial_x\) commutes with \(L=12-\Delta\), differentiating
the \(\mathcal F_6\) equation in \eqref{eq:protected} gives
\(LX_6=-2\mathcal F_0\,\partial_x\mathcal F_0>0\) in the interior
by \eqref{eq:eisenstein-derivative-signs}. Axion reflection
\(x\mapsto-x\) fixes \(x=0\), and composing it with the unit shift
\(T\) gives \(x\mapsto1-x\), which fixes \(x=\tfrac12\).
The coupling is even about each edge, so its axion derivative
vanishes there.

The reflection \(\tau\mapsto1/\bar\tau\) fixes the unit arc.
In polar coordinates \(\tau=re^{i\theta}\), it sends \(r\) to
\(1/r\) at fixed \(\theta\).
Differentiating \(\mathcal F_6(re^{i\theta})
=\mathcal F_6(r^{-1}e^{i\theta})\) at \(r=1\) gives
\((\partial_r\mathcal F_6)(1,\theta)=0\). In these coordinates,
\(X_6=-\partial_x\mathcal F_6
=-\cos\theta\,\partial_r\mathcal F_6
+r^{-1}\sin\theta\,\partial_\theta\mathcal F_6\).
On setting \(r=1\) this becomes
\(X_6(1,\theta)=\sin\theta\,(\partial_\theta\mathcal F_6)(1,\theta)\).
The radial derivative vanishes for every \(\theta\) on the arc, so its
tangential derivative also vanishes,
\((\partial_\theta\partial_r\mathcal F_6)(1,\theta)=0\).

The half-domain lies at \(r\ge1\), so the outward Euclidean normal
derivative on the arc is \(-\partial_r\). We apply it to the full
polar expression for \(X_6\) before setting \(r=1\). For the
tangential derivative, we differentiate \(X_6(1,\theta)\) directly.
This gives
\begin{align}
 -(\partial_r X_6)(1,\theta)
 &=\cos\theta\,(\partial_r^2\mathcal F_6)(1,\theta)
   +X_6(1,\theta), \notag \\
 (\partial_\theta X_6)(1,\theta)
 &=\sin\theta\,(\partial_\theta^2\mathcal F_6)(1,\theta)
   +\cot\theta\,X_6(1,\theta).
 \label{eq:axion-derivatives-on-arc}
\end{align}
Multiplying the second line by \(\cot\theta\) and adding it to the
first gives both second derivatives the coefficient \(\cos\theta\).
The Euclidean Laplacian \(\Delta_e=\partial_x^2+\partial_y^2
=y^{-2}\Delta\) reduces on the unit arc to
\((\Delta_e\mathcal F_6)(1,\theta)
=(\partial_r^2\mathcal F_6)(1,\theta)
 +(\partial_\theta^2\mathcal F_6)(1,\theta)\), since
\((\partial_r\mathcal F_6)(1,\theta)=0\). The coefficient of \(X_6\) is
\(1+\cot^2\theta=\csc^2\theta\).
Writing \(B=-\partial_r+\cot\theta\,\partial_\theta\), we obtain
\be
 (B-\csc^2\theta)X_6
 =\cos\theta\,\Delta_e\mathcal F_6
 =\frac{\cos\theta}{y^2}\,\Delta\mathcal F_6 \qquad (r=1).
 \label{eq:physical-oblique}
\ee
The right-hand side is strictly positive on the open arc, since
\(\cos\theta>0\) there and \(\Delta\mathcal F_6>0\) by
\eqref{eq:strict-comparison}.

\paragraph*{Sign of the axion derivative.}
Since \(LX_6>0\), \(X_6\) cannot attain a negative minimum in the
interior. Suppose \(X_6\) attains a negative minimum over the half-domain at a
point on the open unit arc. Its tangential derivative vanishes there,
and \(\partial_r X_6\ge0\) since increasing \(r\) moves into the
half-domain. Thus \(BX_6=-\partial_r X_6\le0\), while \(-\csc^2\theta\,X_6>0\).
The boundary condition \eqref{eq:physical-oblique} requires their
sum to be positive, which is compatible with a negative minimum
on the arc.

To exclude a negative minimum on the arc, set \(u=X_6/\Phi\)
throughout the half-domain, with \(\Phi>0\). We find
\((B-\csc^2\theta)X_6
=\Phi\,Bu+\bigl(B\Phi-\Phi\csc^2\theta\bigr)u\).
We choose \(\Phi(y)=y^{-3}+y/4\) so that the coefficient of \(u\)
is positive on the arc. Writing \(y=r\sin\theta\)
and applying \(B\) before setting \(r=1\), we find
\be
 B\Phi-\Phi\csc^2\theta
 =(2-4\cot^2\theta)y^{-3}-\tfrac12 y
 \ge \tfrac23 y^{-3}-\tfrac12 y
 \ge \tfrac16 ,
 \label{eq:boundary-barrier}
\ee
where we used \(0\le\cot^2\theta\le1/3\) and \(0<y\le1\)
on the unit arc.

Writing \(X_6=\Phi u\), the boundary condition \eqref{eq:physical-oblique}
becomes
\be
 \Phi\,Bu+\bigl(B\Phi-\Phi\csc^2\theta\bigr)u
 =\frac{\cos\theta}{y^2}\,\Delta\mathcal F_6
 \qquad (r=1).
 \label{eq:arc-minimum-contradiction}
\ee
By \eqref{eq:boundary-barrier}, the coefficient of \(u\) is positive
along the entire arc. On the open arc, the right-hand side is also
positive, so \(u\le0\) implies \(Bu>0\).
The estimate \(X_6=O(1)\) from Appendix~\ref{app:uniform-cusp} and
 \(\Phi\ge y/4\) give \(u=X_6/\Phi=O(y^{-1})\) as
\(y\to\infty\), uniformly in \(x\). If \(u\) takes a negative value,
it therefore attains its minimum at finite \(y\). Since \(u\) vanishes
on both vertical edges, this minimum lies either in the interior or
on the open arc.

At an interior minimum of \(u\), we have \(\nabla u=0\) and
\(\Delta u\ge0\). Since \(X_6=\Phi u\) and \(L\Phi=3y\), it follows
that \(LX_6=3yu-\Phi\Delta u\) at that point. If \(u\le0\), this
gives \(LX_6\le0\), contradicting \(LX_6>0\).
If \(u\) attains its minimum over the half-domain on the open arc,
then \(\partial_\theta u=0\) and \(-\partial_r u\le0\), so \(Bu\le0\).
If \(u\le0\) there, this contradicts \(Bu>0\) from
\eqref{eq:arc-minimum-contradiction}. Hence \(u\ge0\) throughout the half-domain. A zero in
either location would then itself be a minimum and give the same
contradiction. Since \(\partial_x\mathcal F_6=-\Phi u\), we conclude that
\be
\partial_x\mathcal F_6<0,
 \label{eq:physical-axion-sign}
\ee
in the interior and on the open unit arc.

\paragraph*{Dependence on the inverse string coupling.}
We now determine the sign of \(\partial_y\mathcal F_6\) throughout
the half-domain. We apply \(L=12-y^2\Delta_e\) to the derivative of \(\mathcal F_6\)
with respect to \(y=1/g_s\) at fixed axion \(x\). Commuting \(L\)
past \(\partial_y\) and using \(L\mathcal F_6=\mathcal F_0^2\), we find
\begin{align}
 L(\partial_y\mathcal F_6)
 &=\partial_y(L\mathcal F_6)+2y\,\Delta_e\mathcal F_6 \notag \\
 &=2\mathcal F_0\,\partial_y\mathcal F_0
   +\frac{2}{y}\Delta\mathcal F_6 .
 \label{eq:height-derivative}
\end{align}
Since \(\mathcal F_0>0\) and \eqref{eq:eisenstein-derivative-signs}
gives \(\partial_y\mathcal F_0\ge0\) on the half-domain, the source
derivative \(2\mathcal F_0\,\partial_y\mathcal F_0\) is nonnegative.
The term \((2/y)\Delta\mathcal F_6\) is strictly positive because
\(y>0\) and \(\Delta\mathcal F_6>0\) by \eqref{eq:strict-comparison}.
Thus \(L(\partial_y\mathcal F_6)>0\) throughout the half-domain.

On the unit arc, the radial condition
\(\partial_r \mathcal F_6=x\partial_x\mathcal F_6+y\partial_y\mathcal F_6=0\) gives
\(\partial_y\mathcal F_6=(x/y)X_6\). Since \(X_6>0\) on the
open arc, \(\partial_y\mathcal F_6>0\) there. At the two endpoints,
\(\partial_y\mathcal F_6=0\) by modular symmetry. Near the cusp, \eqref{eq:uniform-physical-cusp} gives
\(\partial_y\mathcal F_6=\tfrac12 a^2y^2+O(1)\) uniformly in \(x\).
Thus \(\partial_y\mathcal F_6>0\) for all sufficiently large \(y\).

Since \(\partial_y\mathcal F_6\) is nonnegative on the unit arc and
positive for all sufficiently large \(y\), it would attain a negative
minimum in the interior or on an open vertical edge if it were negative
anywhere in the half-domain. Reflection across either vertical edge
preserves \(\partial_y\mathcal F_6\), so an edge minimum is also a
local minimum in the upper half-plane. At a local minimum of
\(\partial_y\mathcal F_6\), we have
\(\Delta(\partial_y\mathcal F_6)\ge0\). Since \(L=12-\Delta\),
\eqref{eq:height-derivative} gives
\(0<L(\partial_y\mathcal F_6)\le12\,\partial_y\mathcal F_6\)
at that point. This rules out a negative minimum of $\partial_y \mathcal{F}_6$. 

Throughout the half-domain, \(\partial_y\mathcal F_6\ge0\). A zero in the interior or on an open
vertical edge would then itself be a minimum, which the same inequality
excludes. Together with positivity on the open unit arc, this gives
\be
 \partial_y\mathcal F_6>0
 \label{eq:physical-dilaton-sign}
\ee
throughout the half-domain except at \(i\) and \(\omega+1\).
At fixed axion, \(y=e^{-\phi}\) gives
\(\partial_\phi\mathcal F_6=-y\,\partial_y\mathcal F_6\), so the
dilaton derivative is strictly negative away from these two points.
Both points are stationary by modular symmetry, and
\eqref{eq:physical-dilaton-sign} excludes any other critical point
of \(\mathcal F_6\) in the half-domain.

\paragraph*{The global minimum at \(\omega\).}
At fixed \(x\), \(\mathcal F_6\) increases strictly with \(y\), so its
minimum on each vertical line in the half-domain occurs where the line
meets the unit arc. On the open arc, \(y(x)=\sqrt{1-x^2}\) and
\(y'=-x/y\). Using \(\partial_y\mathcal F_6=(x/y)X_6\) and
\(x^2+y^2=1\), we find
\be
 \frac{d}{dx}\mathcal F_6(x+i y(x))
 =-\frac{X_6}{y^2}<0 .
\ee
Thus \(\mathcal F_6\) decreases strictly along the arc from \(i\) to
\(\omega+1\), the unique minimizer in the half-domain.

 Axion reflection fixes
\(i\) and sends \(\omega+1\) to the modularly equivalent point
\(\omega\). Hence, up to modular transformations, the only critical points
of \(\mathcal F_6\) are \(i\) and \(\omega\), and throughout the
upper half-plane we have
\be
 \mathcal F_6(\tau)\ge\mathcal F_6(\omega),\qquad
 \mathcal F_6(\tau)=\mathcal F_6(\omega)
 \quad\Longleftrightarrow\quad
 \tau\in\mathrm{PSL}(2,\mathbb Z)\cdot\omega .
 \label{eq:physical-global-min}
\ee
By \eqref{eq:omega-hessian} and \eqref{eq:strict-comparison}, both
eigenvalues of the hyperbolic Hessian at \(\omega\) equal
\(\tfrac12\Delta\mathcal F_6(\omega)>0\), so the minimum is nondegenerate.

\paragraph*{The saddle at \(i\).}
Starting at \(i\), increasing \(x\) along \(y=1\) lowers
\(\mathcal F_6\) by \eqref{eq:physical-axion-sign}, while increasing
\(y\) along \(x=0\) raises it by \eqref{eq:physical-dilaton-sign}.
Thus \(i\) is a saddle. To prove nondegeneracy, we show that its
axion curvature \((\partial_x^2\mathcal F_6)(i)\) is strictly negative.

At fixed \(y\), we expand \(\mathcal F_6\) in \(x\) over one axion
period. By axion reflection, only cosine terms appear. Writing
\(v_n(y)\) for its Fourier coefficients, we have
\begin{align}
  v_n(y)&=\int_0^1\mathcal F_6(s+iy)\cos(2\pi ns)\,ds,
       \qquad n\ge0, \notag \\
  \mathcal F_6(x+i)&=v_0(1)+2\sum_{n\ge1}v_n(1)\cos(2\pi nx).
\end{align}
Since \(\cos(2\pi n x)\) has negative second derivative at \(x=0\)
for \(n\ge1\), it suffices to show that \(v_n(1)>0\) for all such \(n\). We establish this positivity in Appendix~\ref{app:fourier-modes} using
the Fourier expansion of \((12-\Delta)\mathcal F_6=\mathcal F_0^2\).
The same appendix also shows that \(\sum_{n\ge1}n^2|v_n(1)|<\infty\),
so we may differentiate the cosine series twice term by term.

At \(x=0\) this gives
\be
 (\partial_x^2\mathcal F_6)(i)
 =-8\pi^2\sum_{n\ge1}n^2v_n(1)<0 .
 \label{eq:physical-saddle-hessian}
\ee
The Hessian at \(i\) is diagonal by \eqref{eq:i-hessian}, and its
trace \(\Delta\mathcal F_6(i)\) is positive by
\eqref{eq:strict-comparison}. Since \((\partial_x^2\mathcal F_6)(i)<0\),
it follows that \((\partial_y^2\mathcal F_6)(i)>0\), so \(i\) is a
nondegenerate saddle. To quadratic order, an axion displacement
lowers \(\mathcal F_6\), while a dilaton displacement raises it.

\begin{statement}{Monotonicity and critical points of $\mathcal F_6$}
The axion derivative \(\partial_x\mathcal F_6\) is negative in the
interior of the half-domain \eqref{eq:chamber} and on the open unit
arc. It vanishes on both vertical edges. The derivative
\(\partial_y\mathcal F_6\) is positive throughout the half-domain
except at \(i\) and \(\omega+1\), where it vanishes.
Up to modular transformations, the only critical points of
\(\mathcal F_6\) are the nondegenerate saddle at \(i\) and the
nondegenerate global minimum at \(\omega\).
\end{statement}

\section{The axio-dilaton from the \texorpdfstring{\(R^4\)}{R4} and \texorpdfstring{\(D^6R^4\)}{D6R4} couplings}
\label{sec:determining-axio-dilaton}

In the half-domain, fixing \(\mathcal F_0\) above its minimum
\(\mathcal F_0(\omega)\) selects a single curve of vacua. We show
that \(\mathcal F_6\) increases strictly with the axion along this
curve, so the two couplings together determine \(\tau\) up to modular
transformations and axion reflection. The values of \(\mathcal F_6\) at the two endpoints of each level
curve give its minimum and maximum at fixed \(\mathcal F_0\).
As \(\mathcal F_0\) varies, the images of these endpoints trace
the boundary of the allowed region in coupling space. We characterize this boundary near the
images of the elliptic points and compute the width of the region
at weak coupling.

\subsection{Level curves and uniqueness of the background}

At fixed \(x\), \(\mathcal F_0\) increases strictly with \(y\) by
\eqref{eq:eisenstein-derivative-signs} and tends to infinity at the
cusp. Thus the level equation \(\mathcal F_0(x+iy)=A\) determines a
unique height \(y_A(x)\) in the half-domain precisely when
\(\mathcal F_0(x+i\sqrt{1-x^2})\le A\). Along the unit arc,
\(\mathcal F_0\) decreases strictly with \(x\) from \(\mathcal F_0(i)\)
to \(\mathcal F_0(\omega+1)=\mathcal F_0(\omega)\) by
\eqref{eq:unit-arc-derivative}. Hence \(\omega+1\) is the unique
minimizer in the half-domain. For each \(A>\mathcal F_0(\omega)\),
the axion values attained along the level curve form a closed interval
with right endpoint \(x=\tfrac12\).

For each \(x\) in the interior of the allowed axion interval,
\(\partial_y\mathcal F_0\) is positive at \(x+i y_A(x)\), so the
height \(y_A(x)\) varies smoothly with \(x\). Increasing \(x\) at
fixed height lowers \(\mathcal F_0\), so the height must rise to keep
\(\mathcal F_0=A\). The Eisenstein sum gives \(\mathcal F_0(x+iy)\ge a y^{3/2}\), where
\(a=\zeta(3)/32\), so \(y_A(x)\le (A/a)^{2/3}\) along the level curve.
Since \(y_A\) is increasing and bounded, its limit at either endpoint
must, by continuity of \(\mathcal F_0\), be the unique height there
for which \(\mathcal F_0=A\).

At fixed height, \(\mathcal F_6\) decreases with \(x\) by
\eqref{eq:physical-axion-sign}. Along the level curve \(\mathcal F_0=A\),
however, the height also rises, and this contributes positively to the
change in \(\mathcal F_6\) by \eqref{eq:physical-dilaton-sign}. To
determine the sign of the derivative along the curve, we introduce
the Jacobian
\be
 J_{6,0}=\frac{\partial(\mathcal F_6,\mathcal F_0)}{\partial(x,y)}
 =(\partial_x\mathcal F_6)(\partial_y\mathcal F_0)
  -(\partial_y\mathcal F_6)(\partial_x\mathcal F_0).
 \label{eq:jacobian-def}
\ee
Between the endpoints, differentiating \(\mathcal F_0(x+i y_A(x))=A\)
gives \(y_A'(x)=-\partial_x\mathcal F_0/\partial_y\mathcal F_0\).
It follows that
\be
 \frac{d}{dx}\mathcal F_6(x+i y_A(x))
 =\partial_x\mathcal F_6+y_A'(x)\,\partial_y\mathcal F_6
 =\frac{J_{6,0}}{\partial_y\mathcal F_0}.
 \label{eq:level-derivatives}
\ee
On the boundary of the half-domain, \(J_{6,0}=0\) by reflection
symmetry. In the interior, both products in \eqref{eq:jacobian-def}
are negative, so the sign of \(J_{6,0}\) depends on their relative
magnitudes. Appendix~\ref{app:jacobian-sign} proves that \(J_{6,0}>0\)
using interval bounds on the Fourier sums for \(y\le2\) and a
comparison argument for \(y\ge2\).

For \(A>\mathcal F_0(\omega)\), \eqref{eq:level-derivatives} shows
that \(\mathcal F_6\) increases strictly with \(x\) along the level
curve \(\mathcal F_0=A\). By continuity, it takes every value between
its endpoint values exactly once. Thus, at fixed \(\mathcal F_0=A\),
the value of \(\mathcal F_6\) determines the axion \(C_0=x\) and
hence the string coupling \(g_s=1/y_A(x)\). At the minimum
\(A=\mathcal F_0(\omega)\), the level consists of the single point
\(\omega+1\) in the half-domain.

In the interior of the half-domain, \(J_{6,0}>0\) ensures that
\(\tau\) depends smoothly on \((\mathcal F_0,\mathcal F_6)\).
As the two couplings approach their values at a boundary point,
\(\mathcal F_0\) stays bounded. The height bound
\(y\le(\mathcal F_0/a)^{2/3}\) then keeps \(\tau\) away from the cusp.
Since both couplings are continuous functions of \(\tau\), any limiting
background must give those same two values. These values determine a
unique point in the closed half-domain, so \(\tau\) approaches that
boundary point.

\begin{statement}{Uniqueness of the background}
For each \(A>\mathcal F_0(\omega)\), the coupling \(\mathcal F_6\)
increases strictly with the axion along the level curve
\(\mathcal F_0=A\) in the half-domain \eqref{eq:chamber}.
Each allowed pair \((\mathcal F_0,\mathcal F_6)\) therefore determines
a unique \(\tau\) in the half-domain, fixing the axio-dilaton background
up to modular transformations and axion reflection.
The inverse map is smooth in the interior of the allowed region and
continuous up to its boundary.
\end{statement}

\subsection{The allowed region in coupling space}
\label{sec:allowed-region}

On the curve \(\mathcal F_0=A\) in the half-domain, let \(q_L(A)\) and
\(q_R(A)\) denote the values of \(Q\) at the endpoints with the smallest
and largest axion \(x\), respectively. Since \(Q=\mathcal F_6/A^2\)
along this curve, \(Q\) also increases strictly with \(x\) for
\(A>\mathcal F_0(\omega)\) and takes every value from \(q_L(A)\)
to \(q_R(A)\). At the minimum \(A=\mathcal F_0(\omega)\), the endpoints
coincide at \(\omega+1\), where \(Q=Q(\omega)\). Thus the allowed pairs
\((\mathcal F_0,Q)=(A,q)\) are those satisfying
\be
 A\ge\mathcal F_0(\omega),\qquad q_L(A)\le q\le q_R(A).
 \label{eq:allowed-region}
\ee
As \(A\) increases from its minimum, the left endpoint follows the unit
arc from \(\omega+1\) to \(i\) and then moves up the imaginary axis.
The right endpoint moves up the line \(x=1/2\) from \(\omega+1\). We illustrate \eqref{eq:allowed-region} in Appendix~\ref{app:example}
by computing the range of \(Q\) for a chosen value of \(\mathcal F_0\).
In this example \(A>\mathcal F_0(i)\), so the left and right endpoints
lie on \(x=0\) and \(x=\tfrac12\), respectively. On each edge we
solve \(\mathcal F_0=A\) for the height and evaluate \(Q=\mathcal F_6/A^2\)
there to obtain \(q_L(A)\) and \(q_R(A)\).

Like \(\mathcal F_6\), \(Q\) has a positive \(y\)-derivative throughout
the half-domain except at \(i\) and \(\omega+1\). At fixed axion \(x\),
\(Q\) therefore decreases strictly as the string coupling \(g_s=1/y\)
increases (see Appendix~\ref{app:ratio-dilaton}). Since
\(Q\to1/6\) at the cusp, each \(q\) in the range
\(Q(x+i\sqrt{1-x^2})\le q<1/6\) determines a unique \(g_s\) at
that axion. The elliptic points are stationary, and \(\partial_y Q>0\)
excludes any other critical point in the half-domain. By axion
reflection, \(i\) and \(\omega\) are therefore the only critical
points of \(Q\) up to modular transformations. 

On the open unit arc, reflection across the arc gives
\(x\partial_x Q+y\partial_y Q=0\), so the derivative
along the arc is \(dQ/dx=-\partial_y Q/(xy)<0\). Thus \(Q\) increases
strictly from \(\omega+1\) to \(i\).
Since \(Q\) also increases with \(y\) at fixed \(x\), its minimum in
the half-domain occurs only at \(\omega+1\). Hence
\(\mathcal F_6\ge Q(\omega)\mathcal F_0^2\), with equality precisely
on the modular orbit of \(\omega\). Numerically,
\(Q(\omega)\simeq 0.09953\) (Appendix~\ref{app:example}).

\begin{figure}[htbp]
 \centering
 \includegraphics[width=.98\linewidth]{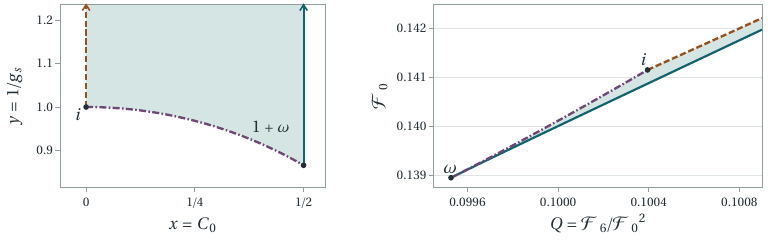}
\caption{The axio-dilaton half-domain (left) and its image in the
\((Q,\mathcal F_0)\) plane near the elliptic points (right).
The lower boundary \(x=\tfrac12\) (solid) and the unit-arc branch
(dash-dotted) share a tangent at the image of \(\omega\).
The upper boundary has a corner at the image of \(i\), where the
unit-arc branch meets the imaginary-axis branch (dashed).}
 \label{fig:chamber-image}
\end{figure}

On each vertical edge, both \(A=\mathcal F_0\) and \(Q\) increase
strictly with \(y\). Since \(x\) is fixed there,
\(dQ/dA=(\partial_y Q)/(\partial_y\mathcal F_0)>0\) on the open edge.
Along the unit arc, both \(A\) and \(Q\) increase strictly from
\(\omega+1\) to \(i\). Thus both endpoint values \(q_L(A)\) and
\(q_R(A)\) increase strictly with \(A\). At fixed \(Q=q\), inverting \eqref{eq:allowed-region} gives the
smallest and largest allowed values of the \(R^4\) coupling,
\be
 Q(\omega)\le q<\tfrac16,\qquad
 A_{\min}(q)=q_R^{-1}(q)\le\mathcal F_0\le q_L^{-1}(q)=A_{\max}(q).
 \label{eq:allowed-A}
\ee
Figure~\ref{fig:chamber-image} shows the allowed region in the
\((Q,\mathcal F_0)\) plane near the images of \(i\) and \(\omega\).

\paragraph*{The boundary at \(\omega\) and \(i\).}
Let \(r\) be the hyperbolic distance from \(p=\omega+1\) to \(\tau\).
By \eqref{eq:omega-hessian}, the quadratic terms in \(\mathcal F_0\)
and \(Q\) are independent of direction at \(p\). In particular, as
\(\tau\) approaches \(p\) along the unit arc or the edge \(x=\tfrac12\),
\begin{align}
  \mathcal F_0(\tau)-\mathcal F_0(p)
    &= \tfrac14\Delta\mathcal F_0(p)\,r^2+O(r^3), \notag \\
  Q(\tau)-Q(\omega)
    &= \tfrac14\Delta Q(p)\,r^2+O(r^3).
\end{align}
Since \(\Delta Q(p)>0\) by \eqref{eq:elliptictrace}, the ratio of
the two variations gives the same limiting slope on both edges,
\be
 s_\omega=\lim_{\tau\to p}
 \frac{\mathcal F_0(\tau)-\mathcal F_0(p)}{Q(\tau)-Q(\omega)}
 =\frac{\Delta\mathcal F_0(p)}{\Delta Q(p)}.
 \label{eq:omega-tangent-slope}
\ee
The upper and lower boundaries first separate at order
\((Q-Q(\omega))^{3/2}\) (Appendix~\ref{app:localjets}).

As \(Q\) increases through \(Q(i)\), the upper boundary passes from
the unit-arc branch to the imaginary-axis branch. The limiting slope
\(d\mathcal F_0/dQ\) is smaller on the imaginary-axis branch, producing
a corner at the image of \(i\) (Appendix~\ref{app:localjets}). Both
this corner and the common tangent at the image of \(\omega\) persist
in the \((\mathcal F_0,\mathcal F_6)\) plane, since
\(\mathcal F_6=Q\mathcal F_0^2\) gives a smooth, invertible change
of coordinates for \(\mathcal F_0>0\).

\paragraph*{The imaginary part at order \(D^8R^4\).}
We write the full contribution at order \(D^8R^4\) to the normalized
four-graviton amplitude \(M\) as \(STU\,B_8(S,T,U;\tau)\). It contains the local \(D^8R^4\) interaction and a logarithmic
threshold from massless intermediate states. At this order, the
two-particle discontinuity involves the tree-level supergravity
amplitude and the four-graviton amplitude with one \(R^4\) vertex.
The coefficient of the logarithm is therefore proportional to the
exact \(R^4\) coupling \(\mathcal F_0\) \cite{Agmon}. Matching to the
genus-one amplitude \cite{GRVOneLoop} fixes the proportionality
constant. In the normalization of \eqref{eq:amplitude}, we obtain
\be
 B_8(S,T,U;\tau)
 =\sigma_4\mathcal F_8^{(\mu)}(\tau)
 -\frac{\pi^2}{2880}\,\mathcal F_0(\tau)
  \sum_{P=S,T,U}P^4\log\frac{-P-i0}{\mu}.
 \label{eq:response-threshold}
\ee
Here \(\mathcal F_8^{(\mu)}\) is the real local coefficient at a fixed
dimensionless subtraction scale \(\mu>0\) in Einstein units. In the
physical \(s\)-channel, \(S>0\) and \(T,U<0\). Only the \(S\)-channel logarithm has an imaginary part,
\(\operatorname{Im}\log[(-S-i0)/\mu]=-\pi\), so
\be
 \operatorname{Im}B_8(S,T,U;\tau)
 =\frac{\pi^3 S^4}{2880}\,\mathcal F_0(\tau).
 \label{eq:imaginary-part-bound}
\ee
At fixed \(Q=q\) and fixed Einstein-frame momenta,
\eqref{eq:allowed-A} therefore gives the bounds
\be
 A_{\min}(q)
 \le \frac{2880}{\pi^3 S^4}\,\operatorname{Im}B_8(S,T,U;\tau)
 \le A_{\max}(q).
 \label{eq:imaginary-part-range}
\ee
The vacua that minimize and maximize \(\mathcal F_0\) at this \(q\)
also minimize and maximize \(\operatorname{Im}B_8\), respectively.
The contribution to \(\operatorname{Im}M\) at this order is
\(STU\,\operatorname{Im}B_8\), with \(STU>0\).
The width of the allowed interval for \(\operatorname{Im}B_8\) is
\((\pi^3 S^4/2880)[A_{\max}(q)-A_{\min}(q)]\).
In the next subsection we compute the leading behavior of
\(A_{\max}(q)-A_{\min}(q)\) as \(q\to1/6^-\).

\subsection{Width of the allowed region at weak coupling}

In perturbation theory, the continuous axion shift symmetry makes
\(\mathcal F_0\) and \(\mathcal F_6\) independent of \(x=C_0\).
Varying \(y=1/g_s\) therefore traces a single curve in the
\((Q,\mathcal F_0)\) plane. D-instantons generate the axion dependence
that gives the allowed region its width. Near the cusp we compute
the horizontal width \(\Delta q(A)=q_R(A)-q_L(A)\) at fixed
\(\mathcal F_0=A\) and the vertical width
\(\Delta A(q)=A_{\max}(q)-A_{\min}(q)\) at fixed \(Q=q\).
The first Fourier harmonic gives the leading contribution to both
widths, with exponential suppression \(e^{-2\pi y}=e^{-2\pi/g_s}\).

\paragraph*{Horizontal width at fixed \(\mathcal F_0\).}
For \(A>\mathcal F_0(i)\), the level curve \(\mathcal F_0=A\) meets
both vertical edges of the half-domain. Write \(Y=y_A(0)\) for its
height at \(x=0\) and \(Y+\delta Y=y_A(1/2)\) for its height at
\(x=1/2\). Since \(\mathcal F_6=A^2Q\) along the curve, the increase
in \(\mathcal F_6\) between these endpoints is \(A^2\Delta q(A)\).
We evaluate this difference as \(A\to\infty\), or equivalently \(Y\to\infty\).

Write the Fourier expansion of \(\mathcal F_0=\mathbb E_{3/2}/64\)
in the axion as
\be
 \mathcal F_0(x+iy)=u_0(y)+2\sum_{n\ge1}u_n(y)\cos(2\pi n x).
\ee
The zero mode and first harmonic are \cite{GMV}
\begin{align}
 u_0(y)&=ay^{3/2}+by^{-1/2},\qquad
 a=\frac{\zeta(3)}{32},\quad b=\frac{\pi^2}{96}, \notag \\
 u_1(y)&=\frac{\pi}{8}\sqrt y\,K_1(2\pi y)
 =\frac{\pi}{16}e^{-2\pi y}
 \left[1+\frac{3}{16\pi y}+O(y^{-2})\right].
 \label{eq:first-eisenstein-modes}
\end{align}
The modes with \(n\ge2\) together contribute \(O(e^{-4\pi y})\),
uniformly in \(x\). At height \(Y\), moving from \(x=0\) to
\(x=\tfrac12\) reverses the sign of the first harmonic. Since
\(\mathcal F_0(iY)=A\), this gives
\(A-\mathcal F_0(\tfrac12+iY)=4u_1(Y)+O(e^{-4\pi Y})\).
To restore \(\mathcal F_0=A\) at \(x=\tfrac12\), we raise the height
to \(Y+\delta Y\). Expanding the level equation to first order in
\(\delta Y\) and using
\(\partial_y\mathcal F_0(\tfrac12+iY)=u_0'(Y)+O(e^{-2\pi Y})\)
from the Fourier series gives
\be
 \delta Y=\frac{4u_1(Y)}{u_0'(Y)}
 \bigl[1+O(e^{-2\pi Y})\bigr]
 =\frac{\pi}{6a}Y^{-1/2}e^{-2\pi Y}
 \left[1+\frac{3}{16\pi Y}+O(Y^{-2})\right].
 \label{eq:endpoint-height-difference}
\ee

With the height shift \(\delta Y\) determined, we now compute
\(A^2\Delta q(A)\) from the difference in \(\mathcal F_6\) between
the two endpoints. For this we use the Fourier expansion
\be
 \mathcal F_6(x+iy)=v_0(y)+2\sum_{n\ge1}v_n(y)\cos(2\pi n x).
 \label{eq:F6-fourier-expansion}
\ee
Changing \(x\) from \(0\) to \(1/2\) at height \(Y\) reverses the sign
of each odd harmonic. Adding the change in \(\mathcal F_6\) from
raising the height at \(x=1/2\) gives
\begin{align}
 A^2\Delta q(A)
 &=-4\!\sum_{\substack{n\ge1\\n\ \mathrm{odd}}}v_n(Y)
   +\int_Y^{Y+\delta Y}\partial_y\mathcal F_6(\tfrac12+it)\,dt \notag \\
 &=\frac{\pi a}{12}Y^{3/2}e^{-2\pi Y}
   \left[1-\frac{45}{16\pi Y}+O(Y^{-3/2})\right].
 \label{eq:endpoint-mode-difference}
\end{align}
The height shift gives the leading contribution. By
\eqref{eq:uniform-physical-cusp}, the height integral is
\(\tfrac12 a^2Y^2\,\delta Y[1+O(Y^{-2})]\), so its first relative
correction is the \(3/(16\pi Y)\) term in \(\delta Y\).
At fixed height, the first harmonic contributes \(-4v_1(Y)\), where
\(v_1(Y)=e^{-2\pi Y}[(a/16)\sqrt Y+O(1)]\) \cite{GMV}.
Relative to the leading term in \eqref{eq:endpoint-mode-difference},
this gives \(-3/(\pi Y)\) at order \(1/Y\), bringing the total
correction to \(-45/(16\pi Y)\). The higher odd harmonics are
exponentially smaller by \eqref{eq:cusp-higher-mode-decay}.

To express the horizontal width in terms of \(A\), let
\(Y_*=(A/a)^{2/3}\).
Inverting \(A=aY^{3/2}+bY^{-1/2}+O(e^{-2\pi Y})\) gives
\(Y=Y_*-2b/(3aY_*)+O(Y_*^{-3})\). The difference between \(Y\)
and \(Y_*\) contributes at order \(Y_*^{-1}\) in the exponential.
Substituting in \eqref{eq:endpoint-mode-difference} and dividing by \(A^2\) gives
\be
  \Delta q(A)=\frac{\pi}{12A}e^{-2\pi Y_*}
 \left[1+\left(\frac{4\pi b}{3a}-\frac{45}{16\pi}\right)
 \frac1{Y_*}+O(Y_*^{-3/2})\right],\qquad A\to\infty .
 \label{eq:cuspwidth}
\ee
Both endpoint values of \(\mathcal F_6\) are asymptotic to \(A^2/6\).
Relative to this value, their separation is
\(6\Delta q(A)\sim \frac{\pi}{2A}e^{-2\pi Y_*}\).

\paragraph*{Vertical width at fixed \(Q\).}
As shown in Sec.~\ref{sec:allowed-region}, \(Q\) increases strictly
with \(y\) at fixed \(x\) and approaches \(1/6\) at the cusp.
Since \(Q(i)\) is the maximum of \(Q\) on the unit arc, each level
curve \(Q=q\) with \(Q(i)<q<1/6\) has a unique height \(y_q(x)\)
for every \(0\le x\le\tfrac12\).
The first two terms in the zero modes of \(\mathcal F_0\) and
\(\mathcal F_6\) give \(Q=\tfrac16-b/(6ay^2)+O(y^{-4})\)
uniformly in \(x\). Setting \(\epsilon=\tfrac16-q\) and
\(Y_q=\sqrt{b/(6a\epsilon)}\), we obtain
\(y_q(x)=Y_q+O(Y_q^{-1})\) uniformly in \(x\) as \(\epsilon\to0^+\).

The zero modes give the leading term in \(\partial_y Q\), and the
first harmonic of \(\mathcal F_0\) gives the leading axion dependence
of \(J_{6,0}\). As \(y\to\infty\), we find
\be
 \partial_y Q=\frac{b}{3ay^3}+O(y^{-5}),\qquad
 \frac{J_{6,0}}{\mathcal F_0^2\sin(2\pi x)}
 \sim\frac{\pi^2}{8y}\,e^{-2\pi y}.
\ee
Both estimates hold uniformly for \(0\le x\le\tfrac12\)
(Appendix~\ref{app:ratio-instanton}). In the second estimate, the
factor \(\sin(2\pi x)\) cancels by \eqref{eq:jacobian-normalizations},
so the quotient has a finite limit at each endpoint.
Along the curve \(Q=q\), differentiating \(Q(x+i y_q(x))=q\)
gives \(y_q'=-\partial_x Q/\partial_y Q\), so
\be
 -\frac{d}{dx}\mathcal F_0(x+i y_q(x))
 =\frac{J_{6,0}}{\mathcal F_0^2\,\partial_y Q}
 =\frac{3\pi^2a}{8b}\,Y_q^2 e^{-2\pi Y_q}
   \sin(2\pi x)\,[1+o(1)].
 \label{eq:cusp-fixed-ratio-profile}
\ee
Thus \(\mathcal F_0\) decreases from \(A_{\max}(q)\) at \(x=0\)
to \(A_{\min}(q)\) at \(x=1/2\). Integrating
\eqref{eq:cusp-fixed-ratio-profile} over this interval gives
\be
 \Delta A(q)\sim\frac{3\pi a}{8b}\,Y_q^2 e^{-2\pi Y_q}
 =\frac{\pi}{16\epsilon}
   \exp\!\left[-2\pi\sqrt{\frac{b}{6a\epsilon}}\,\right],
 \qquad \epsilon\to0^+ .
 \label{eq:cusp-fixed-ratio-width}
\ee
As \(q\to1/6^-\), both endpoint values of \(\mathcal F_0\) grow as
\(aY_q^{3/2}\), while their difference is exponentially small.

\paragraph*{The string tower at infinite distance.}
The cusp expansion \(1/6-Q\sim b/(6ay^2)\) also relates the amplitude
ratio to the mass scale of the fundamental-string oscillator tower.
Along a ray of fixed axion, the distance from a reference height
\(y_0\) to \(y>y_0\) is \(d_{\rm H}=\log(y/y_0)\) in the hyperbolic
metric \eqref{eq:field-metric}. The canonically normalized field
distance in Planck units is \(d=d_{\rm H}/\sqrt{2}\).
With \(M_s=1/\sqrt{\alpha'}\), we have
\(M_s\ell_P=g_s^{1/4}=y^{-1/4}\), so
\be
 M_s\ell_P
 = y_0^{-1/4} e^{-d/\sqrt{8}}
 \sim \left[\frac{6a}{b}\left(\frac16-Q\right)\right]^{1/8},
 \qquad Q\to\tfrac16^- .
\ee
The fundamental-string tower thus realizes the exponential falloff
predicted by the Distance Conjecture \cite{OoguriVafaDistance}, with
the ten-dimensional exponent \(1/\sqrt{8}\).

\section{Low-energy amplitudes near the symmetry points}
\label{sec:response}

We vary the axio-dilaton \(\tau\) while keeping the Einstein-frame
momenta and polarizations of the gravitons fixed. We write
\(M_{\leq 6}=STU(\mathcal F_0+\sigma_2\mathcal F_4+\sigma_3\mathcal F_6)\)
for the sum of the local corrections to \(M\) from \(R^4\) through
\(D^6R^4\) in \eqref{eq:amplitude}. In the physical \(s\)-channel,
\(S>0\) and \(T,U<0\), so \(STU>0\). Since
\(\sigma_2=S^2+T^2+U^2>0\) and \(\sigma_3=3STU\), all three
couplings enter with positive coefficients. Each attains its global
minimum precisely on the modular orbit of \(\omega\)
(Sec.~\ref{sec:protected}), so \(M_{\leq 6}\) has the same minimizers.

At \(\omega\), \(M_{\leq 6}\) increases quadratically in every direction
with the same curvature. At \(i\), an axion displacement lowers it and
a dilaton displacement raises it, both to quadratic order. Thus \(i\)
is a nondegenerate saddle. The derivative signs in
\eqref{eq:eisenstein-derivative-signs}, \eqref{eq:physical-axion-sign}
and \eqref{eq:physical-dilaton-sign} also carry over to the sum.
In particular, \(\partial_y M_{\leq 6}>0\) throughout the half-domain
except at \(i\) and \(\omega+1\). Hence \(M_{\leq 6}\) has no other
critical points up to modular duality.

Let \(\mathcal A_{r;m,n}(p)\) denote the amplitude at \(\tau=p\) with
\(r\) gravitons, \(m\) external \(\delta\tau\) states and \(n\) external
\(\delta\bar\tau\) states, all taken as outgoing. At either symmetry
point the stabilizer leaves the Einstein-frame graviton invariant.
Its action on the linearized scalar fluctuations is
\begin{align}
 (\delta\tau,\delta\bar\tau)
 &\xrightarrow{S} (-\delta\tau,-\delta\bar\tau)
 &&\text{at } \tau=i, \notag \\
 (\delta\tau,\delta\bar\tau)
 &\xrightarrow{ST}
 \bigl(e^{-2\pi i/3}\delta\tau,\,e^{2\pi i/3}\delta\bar\tau\bigr)
 &&\text{at } \tau=\omega.
 \label{eq:scalar-stabilizer-action}
\end{align}
For the amplitude to be nonzero, the scalar phases must multiply to
one. The selection rule \eqref{eq:selection} therefore takes the form
\be
 \mathcal A_{r;m,n}(p)\ne 0
 \quad\Longrightarrow\quad
 \begin{cases}
   m-n\in 2\mathbb Z, & p=i,\\
   m-n\in 3\mathbb Z, & p=\omega.
 \end{cases}
\ee
In particular, the five-point amplitude with four gravitons and one
scalar vanishes at both symmetry points for all allowed momenta.
With two scalars, all three pairs satisfy the rule at \(i\), while
only the mixed pair \(\delta\tau\,\delta\bar\tau\) satisfies it
at \(\omega\).

Write \(\tau=p+\delta\tau\), with \(\delta\tau=\delta x+i\delta y\).
The linear term in each coupling vanishes by \eqref{eq:stationarity}.
Axion reflection at \(i\) and the order-three symmetry at \(\omega\)
each forbid a mixed term \(\delta x\,\delta y\), so
\be
 \mathcal F_{2k}(p+\delta\tau)-\mathcal F_{2k}(p)
 =\tfrac12(\partial_x^2\mathcal F_{2k})(p)\,(\delta x)^2
 +\tfrac12(\partial_y^2\mathcal F_{2k})(p)\,(\delta y)^2
 +O(|\delta\tau|^3).
 \label{eq:protected-background-variation}
\ee
For example, at \(\omega\) the quadratic term in \(\mathcal F_6\) is
proportional to \(\delta\tau\,\delta\bar\tau=(\delta x)^2+(\delta y)^2\).
The interaction \(\mathcal F_6 D^6R^4\) therefore contributes to
\(\mathcal A_{4;1,1}(\omega)\), with one graviton from each linearized
curvature and the two scalars from \(\mathcal F_6\).
At \(i\), we have \(\delta x=\delta C_0\) and, since \(y=e^{-\phi}=1\)
there, \(\delta y=-\delta\phi\) to first order. For \(\mathcal F_6\),
the coefficients of \((\delta C_0)^2\) and \((\delta\phi)^2\) are
therefore \(\tfrac12(\partial_x^2\mathcal F_6)(i)<0\) and
\(\tfrac12(\partial_y^2\mathcal F_6)(i)>0\), respectively.

\paragraph*{The local \(D^8R^4\) coupling.}
At a fixed Einstein-frame subtraction scale \(\mu\), modular invariance
implies that \(\mathcal F_8^{(\mu)}\), if smooth at \(i\) and \(\omega\),
is stationary at both points by \eqref{eq:stationarity}. Supersymmetry
alone does not fix its second derivatives \cite{WY}. At weak coupling,
the sphere amplitude fixes the leading perturbative term
\cite{GVOneLoop}, and the one-instanton disk amplitude fixes the
leading term in the first Fourier mode \cite{Agmon}. The
modular-invariant deformations constructed in
Appendix~\ref{app:unprotected-data} preserve both results. They are even
under axion reflection and preserve the full perturbative expansion,
all terms at exponential order \(e^{-2\pi |k|y}\) in each nonzero
Fourier mode \(k\), and the values of \(\mathcal F_8^{(\mu)}\) at
both elliptic points. Even with these data fixed, the axion and
dilaton curvatures at \(i\) and the common curvature at \(\omega\)
can vary independently. 

To see what amplitude data would fix these curvatures, we apply
\eqref{eq:protected-background-variation} to the local interaction
\(\mathcal F_8^{(\mu)}D^8R^4\). At \(i\), the coefficients of
\((\delta C_0)^2D^8R^4\) and \((\delta\phi)^2D^8R^4\) are
\(\tfrac12\partial_x^2\mathcal F_8^{(\mu)}(i)\) and
\(\tfrac12\partial_y^2\mathcal F_8^{(\mu)}(i)\), respectively.
At \(\omega\), the two diagonal second derivatives are equal, so the coefficient
of \(\delta\tau\,\delta\bar\tau\,D^8R^4\) is
\(\tfrac12\partial_x^2\mathcal F_8^{(\mu)}(\omega)\).
An independent calculation of the four-graviton, two-scalar amplitudes
would therefore fix all three curvatures by matching the local terms
at the same subtraction scale.

\section{Conclusion and outlook}
\label{sec:conclusion}

In this paper we showed that the \(R^4\) and \(D^6R^4\) coefficients
of the ten-dimensional type IIB four-graviton amplitude together
determine the vacuum axio-dilaton up to modular transformations and axion
reflection. Fixing \(\mathcal F_0\) above its minimum selects a single
curve in the half-domain, along which \(\mathcal F_6\) increases
strictly with the axion. As \(\mathcal F_0\) varies, the images of the
two endpoints trace the boundary of the allowed region in the
\((Q,\mathcal F_0)\) plane, where \(Q=\mathcal F_6/\mathcal F_0^2\).
The upper and lower boundaries meet tangentially at the image of
\(\omega\), and the upper boundary has a corner at the image of \(i\). Over the full moduli space, \(Q(\omega)\le Q<1/6\), with the upper
limit approached at the cusp.

Using the modular equation for \(\mathcal F_6\) and its weak-coupling
asymptotics, we classified its critical points. Up to modular transformations, the only critical points are a
nondegenerate global minimum at \(\omega\) and a nondegenerate saddle
at \(i\). At \(i\), an axion displacement lowers
the coupling and a dilaton displacement raises it, both to quadratic
order. The same classification holds for the sum of the protected
local corrections to the normalized amplitude through \(D^6R^4\) at
fixed kinematics in the physical \(s\)-channel. At both symmetry
points, the stabilizer forces the five-point amplitude with four
gravitons and one axio-dilaton scalar to vanish for all allowed momenta.

Near the weak-coupling cusp, the perturbative couplings depend only
on the dilaton and trace a single curve in the \((Q,\mathcal F_0)\)
plane. The first axion harmonic gives the allowed region an
exponentially small width, which we computed both at fixed
\(\mathcal F_0\) and at fixed \(Q\). Both widths carry the
one-instanton factor \(e^{-2\pi/g_s}\), so resolving the axion
through \(\mathcal F_6\) at fixed \(\mathcal F_0\) requires
sensitivity to this effect. The approach of \(Q\) to its tree-level
value also measures how light the fundamental-string oscillator tower
becomes in Planck units, with \(M_s\ell_P\propto(1/6-Q)^{1/8}\)
as \(Q\to1/6^-\).

At order \(D^8R^4\), the range of \(\mathcal F_0\) at fixed \(Q\)
provides bounds on \(\operatorname{Im}B_8\) at fixed Einstein-frame
momenta in the physical \(s\)-channel. For the real local coupling at
fixed subtraction scale, we constructed modular-invariant deformations
that independently vary its three curvatures at \(i\) and \(\omega\).
They preserve its values at both points, its full perturbative
expansion, and all terms at leading exponential order in each nonzero
Fourier mode. We also identified the local four-graviton, two-scalar coefficients
whose independent determination at the same subtraction scale would
fix these three curvatures.

The type IIB example provides a starting point for studying how
low-energy amplitudes reflect the geometry of moduli space and the
physics near its special loci. In theories with additional moduli,
one could ask which directions near a duality fixed point can be
distinguished by scattering and what the amplitudes reveal about the
light spectrum in different infinite-distance limits.

These results suggest several further questions.
\begin{itemize}

\item \emph{Spectral decomposition and modular unfolding.}
At \(i\) and \(\omega\), the leading response of the protected
four-graviton couplings to an axion displacement at fixed dilaton is
quadratic. Spectral methods \cite{Zagier,CP,AM} could help quantify
how sectors of different net D-instanton charge contribute to this
response.

\item \emph{The \(D^8R^4\) curvatures at the symmetry points.}
It would be interesting to see whether the local four-graviton,
two-scalar coefficients identified in Sec.~\ref{sec:response} can
be computed or bounded at \(i\) and \(\omega\). Even bounds at a
fixed subtraction scale would constrain the three curvatures.

\item \emph{Bootstrap bounds and modular symmetry.}
S-matrix bootstrap studies estimate the minimum allowed value of the
\(R^4\) coefficient in ten-dimensional maximally supersymmetric
graviton scattering \cite{GPV10D,Bootstrap}. At fixed \(\mathcal F_0=A\),
the exact type IIB lower edge \(A^2q_L(A)\) provides a benchmark for
a bootstrap lower bound on \(\mathcal F_6\). More broadly, a bootstrap for type IIB amplitudes as functions of
the axio-dilaton could impose \(SL(2,\mathbb Z)\) covariance.

\item \emph{Moduli space after circle compactification.}
For type IIB on a circle of known radius in ten-dimensional Planck
units, the \(R^4\), \(D^4R^4\), and \(D^6R^4\) coefficients in
nine-dimensional Planck units determine their ten-dimensional
counterparts \cite{GRVCompact}. When the radius is allowed to vary,
it would be interesting to determine where these coefficients give
local coordinates on moduli space and what further amplitude data
distinguish vacua at different radii that share all three values.

\end{itemize}

\acknowledgments
This work is supported in part by the Istituto Nazionale
di Fisica Nucleare (INFN) through the ``Gauge Theories,
Strings, Supergravity'' (GSS) research project
(postdoctoral fellowship ref.~28201/2025).
AI tools were used for checks, numerical code development and editorial assistance.

\appendix

\section{Fourier estimates and the geometry of the allowed region}
\label{sec:verification}

In this appendix we prove that the Jacobian \(J_{6,0}\) is positive in
the interior of the half-domain. We bound the truncation error in the Fourier expansion of \(\mathcal F_6\)
and estimate the couplings near the cusp. In the \((Q,\mathcal F_0)\) plane,
we show that the slope of the upper boundary drops at \(Q(i)\) and that
the vertical distance between the two boundaries grows as
\((Q-Q(\omega))^{3/2}\) near \(Q(\omega)\).

Set \(h=\sqrt3/2\) and \(\kappa=2\pi\). For a smooth, even function of the
axion with period one, write
\(g(x+iy)=g_0(y)+2\sum_{n\ge1}g_n(y)\cos(n\kappa x)\).
We denote the Fourier modes of \(\mathcal F_0\), \(\mathcal F_6\)
and \(\mathcal F_0^2\) by \(u_n\), \(v_n\) and \(S_n\), respectively.

\subsection{Uniform weak-coupling estimates}
\label{app:uniform-cusp}

The \(n=0\) terms of the lattice sum \eqref{eq:eisenstein-definition}
contribute \(ay^{3/2}\) to \(\mathcal F_0\), with \(a=\zeta(3)/32\). For \(n\ne0\), set
\(d_n=|n|y\) and \(f_n(v)=(v^2+d_n^2)^{-3/2}\). An interval of length
\(\ell\) contains at most \(1+\ell\) points of \(\mathbb Z+nx\).
Applying this to \(\{v:f_n(v)>t\}\) and integrating over \(0<t<f_n(0)\) gives
\(\sum_m f_n(m+nx)\le f_n(0)+\int_{\mathbb R}f_n(v)\,dv=d_n^{-3}+2d_n^{-2}\).
Multiplying by \(y^{3/2}/64\) and summing over \(n\ne0\) yields
\be
 0\le R_0:=\mathcal F_0-ay^{3/2}\le ay^{-3/2}+by^{-1/2},
 \qquad b=\frac{\zeta(2)}{16}=\frac{\pi^2}{96}.
 \label{eq:eisenstein-cusp-remainder}
\ee
For \(L=12-\Delta\) and \(R_6=\mathcal F_6-a^2y^3/6\),
\eqref{eq:protected} now gives \(LR_6=\mathcal F_0^2-a^2y^3=O(y)\).
Choose \(K\) so that \(|R_6|\le K\) at \(y=1\) and
\(|LR_6|\le12Ky\) for \(y\ge1\). Then
\(L(Ky+\epsilon y^4\pm R_6)\ge0\). For \(\epsilon>0\) both
functions are nonnegative at \(y=1\) and at sufficiently large \(y\),
since \(\mathcal F_6=O(y^3)\) uniformly in \(x\). The minimum
principle on the periodic strip and \(\epsilon\to0\) give \(|R_6|\le Ky\).

The Euclidean Laplacian satisfies \(\Delta_e R_6=(12R_6-LR_6)/y^2
=O(y^{-1})\). On the disk \(B_Y\) of radius \(Y/2\) about \(x+iY\),
\(Y\ge2\), the interior gradient estimate \cite{GT} gives
\be
 |\nabla_e R_6(x+iY)|
 \le K'\left(Y^{-1}\sup_{B_Y}|R_6|+Y\sup_{B_Y}|\Delta_e R_6|\right)=O(1).
 \label{eq:cusp-remainder-gradient}
\ee
Thus \(\partial_x\mathcal F_6=O(1)\) and
\(\partial_y\mathcal F_6=a^2y^2/2+O(1)\). The bounds on \(R_0,R_6\)
give \(Q=1/6+O(y^{-2})\), uniformly in \(x\).

\subsection{Fourier modes of the protected couplings}
\label{app:fourier-modes}

\paragraph{Nonzero modes.}
The Eisenstein series gives \(u_0=ay^{3/2}+by^{-1/2}\). For
\(n\ge1\), its coefficients and their convolution are
\begin{align}
  u_n&=\frac{\pi}{8}\,n\,\sigma_{-2}(n)\sqrt y\,K_1(\kappa n y), \notag \\
  S_n&=2u_0u_n+\sum_{j=1}^{n-1}u_ju_{n-j}
                 +2\sum_{j\ge1}u_ju_{j+n}.
 \label{eq:fourier-source}
\end{align}
Positivity of \(K_1\) gives \(u_n,S_n>0\). Since \(\sigma_{-2}(n)=\sum_{d\mid n}d^{-2}\le\zeta(2)\)
and \(K_1(z)=O(z^{-1/2}e^{-z})\), \(u_n=O(\sqrt n\,e^{-\kappa ny})\)
uniformly for \(y\ge1\) and \(n\ge1\). Modes \(n\ge2\) thus contribute
\(O(e^{-2\kappa y})\) to \(\mathcal F_0\), uniformly in \(x\).
Equation~\eqref{eq:protected} gives
\be
 L_n v_n=S_n,\qquad L_n=12+(\kappa n y)^2-y^2\partial_y^2 .
 \label{eq:projected-fourier-mode}
\ee
The modes \(v_n\) are \(O(y^3)\) at infinity and \(O(y^{-2})\) at zero
\cite{GMV}. To see the latter bound, observe that
\(|\mathcal F_6|/E_3\) and \(\mathcal F_0^2/E_3\) are bounded at the
cusp and continuous on the rest of the fundamental domain. By modularity
they are bounded throughout the upper half-plane. Averaging over one axion
period bounds \(|v_n|\) and \(|S_n|\) by a constant times the zero mode
of \(E_3\), which is \(O(y^{-2})\) as \(y\to0\). This bound also
holds for \(n=0\).

Of the homogeneous solutions
\(\phi_n=\sqrt y\,I_{7/2}(\kappa n y)\) and
\(\chi_n=\sqrt y\,K_{7/2}(\kappa n y)\), only \(\phi_n=O(y^4)\)
is admissible at zero, where \(\chi_n\) grows as \(y^{-3}\).
At infinity \(\chi_n\) decays and \(\phi_n\) grows exponentially.
Their Wronskian is \(\phi_n\chi_n'-\phi_n'\chi_n=-1\) \cite{DLMF}.
For \(r=0,1\), the Green function representation gives
\be
 v_n^{(r)}(y)=\chi_n^{(r)}(y)\int_0^y\!\phi_n(t)S_n(t)\frac{dt}{t^2}
       +\phi_n^{(r)}(y)\int_y^\infty\!\chi_n(t)S_n(t)\frac{dt}{t^2}.
 \label{eq:verify-green}
\ee
The first integrand is bounded at zero and the second decays
exponentially at infinity. Both integrals are positive, so
\(v_n(y)>0\) for \(n\ge1\). For \(r=1\) the two endpoint terms cancel.

\paragraph{Zero mode.}
Write \(S_0=u_0^2+S_*\), with \(S_*=2\sum_{j\ge1}u_j^2\). Since
\(L_0\) acts on \(y^3,y,y^{-1}\) with eigenvalues \(6,12,10\), respectively,
\be
 P(y)=\frac{a^2y^3}{6}+\frac{aby}{6}+\frac{b^2}{10y},
 \qquad L_0P=u_0^2.
 \label{eq:zero-mode-particular}
\ee
For \(v_0-P\), the admissible homogeneous solutions are \(y^4\) at
zero and \(y^{-3}\) at infinity. Their Wronskian is \(-7\), giving
\be
 v_0(y)=P(y)+\tfrac17\left[y^{-3}\int_0^y t^2 S_*(t)\,dt
                       +y^4\int_y^\infty t^{-5}S_*(t)\,dt\right].
 \label{eq:zero-mode-green}
\ee
The moment \(C=\tfrac17\int_0^\infty t^2S_*(t)\,dt=\zeta(6)/27648\)
\cite{GMV} converges since \(S_*\le S_0=O(t^{-2})\) at zero and
\(S_*\) decays exponentially at infinity. It is the coefficient of
\(y^{-3}\) at the cusp. For \(t\ge y\), \(y^4t^{-5}\le y^{-3}t^2\), so
\(0\le v_0-P\le Cy^{-3}\). Differentiating \eqref{eq:zero-mode-green}
also gives \(v_0'-P'\ge-3Cy^{-4}\).
Equations~\eqref{eq:zero-mode-tail} and~\eqref{eq:zero-mode-derivative-tail}
bound the errors in \(P+Cy^{-3}\) and its derivative for \(y\ge0.865\).

\paragraph{Bounds for the Fourier calculation.}
For \(1\le n\le12\), we start the numerical integration at \(d=1/50\)
and bound \(v_n(d)\) by comparison with \(E_3\). In the coprime sum
\eqref{eq:eisenstein-normalized}, each pair up to overall sign
contributes once. The diagonal terms of \(\mathcal F_0^2=a^2E_{3/2}^2\)
therefore sum to \(a^2E_3\). On the fundamental domain,
\eqref{eq:eisenstein-cusp-remainder} gives \(R_0<11/64\) since
\(y\ge h\). Using \(E_3\ge y^3\), we bound
\(\mathcal F_0^2-a^2E_3\le R_0(\mathcal F_0+ay^{3/2})
\le(11/32)\mathcal F_0\). By modularity, for
\(W_6=\mathcal F_6-a^2 E_3/6\) we have everywhere
\be
 0\le LW_6=\mathcal F_0^2-a^2E_3
 \le\tfrac{11}{32}\mathcal F_0=L\bigl(\tfrac{11}{360}\mathcal F_0\bigr).
 \label{eq:small-height-source-comparison}
\ee
At the cusp \(W_6=O(y)\) and \(\mathcal F_0\sim ay^{3/2}\).
The minimum principle applied to \(W_6+\epsilon\mathcal F_0\) and
\((11/360+\epsilon)\mathcal F_0-W_6\), followed by \(\epsilon\to0\),
gives \(0\le W_6\le(11/360)\mathcal F_0\). Since \(W_6\ge0\), each of its Fourier
coefficients at height \(d\) is bounded in modulus by the zero mode of
\(W_6\) at that height, which is at most \((11/360)u_0(d)\). This gives the bound on
\(v_n(d)\) in \eqref{eq:green-lower-endpoint-bounds}.

For \(n\ge13\) and \(0.865\le y\le2\),
Appendix~\ref{app:interval-estimates} gives
\begin{align}
  64^2v_n&\le200(.022)^n+140000(.014)^n, & 64u_n&\le25n(.005)^n, \notag \\
  |v_n'|&\le11n v_n, & |u_n'|&\le7n u_n .
 \label{eq:mode-tail-bounds}
\end{align}
In particular, \(\sum_{n>12}n^4v_n<5\cdot10^{-15}/64^2\) and
\(\sum_{n>12}n^4u_n<1.2\cdot10^{-23}/64\).

\subsection{The Jacobian in the interior and on the boundary}
\label{app:jacobian-sign}

The gradients of \(\mathcal F_0\) and \(\mathcal F_6\) are tangent to
each open edge by reflection and vanish at the two elliptic points.
Thus \(J_{6,0}=0\) on the boundary. To study its sign in the interior,
set \(\vartheta=\kappa x\) and \(c=\cos\vartheta\). The Chebyshev identity
\(\sin(n\vartheta)=\sin\vartheta\,U_{n-1}(\cos\vartheta)\) gives
\(\partial_x g=-4\pi\sin\vartheta\,D_g\), where
\(D_g(c,y)=\sum_{n\ge1}n g_n(y)U_{n-1}(c)\).
We define the reduced Jacobian on the closed half-domain by
\be
 \mathcal D(c,y)\equiv
 D_{\mathcal F_0}\,\partial_y\mathcal F_6
 -D_{\mathcal F_6}\,\partial_y\mathcal F_0 .
 \label{eq:reduced-jacobian}
\ee
Factoring the common sine out of \(J_{6,0}\) and using
\(Q=\mathcal F_6/\mathcal F_0^2\) gives
\be
 J_{6,0}=4\pi\sin(\kappa x)\,\mathcal D,\qquad
 \frac{\partial(Q,\mathcal F_0)}{\partial(x,y)}
    =\frac{J_{6,0}}{\mathcal F_0^2}.
 \label{eq:jacobian-normalizations}
\ee
Since \(\sin(\kappa x)>0\) in the interior, it suffices to prove
\(\mathcal D>0\) there. For \(y\le2\) we use the Fourier expansion of
\(\mathcal D\) and bound its derivatives near the unit arc, where it
vanishes. For \(y\ge2\) we use the finite-height bounds as boundary
data for the mode equations.

\paragraph{The interior up to \(y=2\).}
The reduced Jacobian vanishes on the open unit arc and, by continuity,
at its endpoints. For \(h<y\le1\), the arc is at
\(c_a(y)=\cos(\kappa\sqrt{1-y^2})\), and the half-domain has
\(-1\le c\le c_a(y)\). We integrate from the arc at fixed height
when \(y\le1\), and from \(i\) along the imaginary axis and then at
fixed height when \(y>1\). This gives
\begin{align}
 \mathcal D(c,y)&=-\int_c^{c_a(y)}\partial_c\mathcal D(s,y)\,ds,
       && h<y\le1, \notag \\
 \mathcal D(c,y)&=\int_1^y\partial_y\mathcal D(1,t)\,dt
                 -\int_c^1\partial_c\mathcal D(s,y)\,ds,
       && 1<y\le1.02 .
 \label{eq:jacobian-from-boundary}
\end{align}
The first two rows of Table~\ref{tab:jacobian-bounds} show that
\(\partial_c\mathcal D<0\) throughout these ranges and
\(\partial_y\mathcal D(1,y)>0\) for \(1\le y\le1.02\).
Thus \(\mathcal D>0\) in the interior up to \(y=1.02\). For
\(1.02\le y\le2\), the next two rows bound \(\mathcal D\) directly,
using 96 angular intervals on \(0\le\kappa x\le\pi\) per height
interval. We computed the bounds in Table~\ref{tab:jacobian-bounds}
using interval arithmetic implemented with the C++ standard library.
Appendix~\ref{app:interval-estimates} bounds the errors from numerical
integration and truncation of the Fourier series.

\begin{table}[htbp]\centering\small
\begin{tabular}{@{}ll@{}}
\toprule
Range & Bound\\
\midrule
\([h,1.02]\), all \(c\) & \(64^3\partial_c\mathcal D<-0.0004092\)\\
\([1,1.02]\), \(c=1\) & \(64^3\partial_y\mathcal D>0.02176\)\\
\([1.02,1.58]\), all \(c\) & \(64^3\mathcal D>0.0002247\)\\
\([1.58,2]\), all \(c\) & \(64^3\mathcal D>0.00021445\)\\
\([h,1.2]\), all \(c\) & \(64^2 A_1>0.00213\)\\
\bottomrule
\end{tabular}
\caption{Interval bounds on the reduced Jacobian and on \(A_1\)
in \eqref{eq:first-ratio-mode-bound}, which controls the sign of \(Q_x\)
near the unit arc. The height grid has spacing \(1/6000\).
The bounds hold on the closed ranges shown, with \(c\in[-1,1]\)
where indicated.}
\label{tab:jacobian-bounds}
\end{table}

For the first row, multiplying the Fourier sums truncated at mode
twelve gives the coefficients \(\gamma_1,\ldots,\gamma_{24}\) in
\eqref{eq:jacobian-harmonic-coefficients}.
Since \(U'_0=0\), \(U'_1=2\) and \(|U'_{j-1}|\le j(j^2-1)/3\),
\be
 \partial_c\!\sum_{j=1}^{24}\gamma_jU_{j-1}(c)
 \le 2\gamma_2+\tfrac13\sum_{j=3}^{24}j(j^2-1)|\gamma_j| .
\ee
For the second row, the differential equations for \(\mathcal F_0\)
and \(\mathcal F_6\) give the second height derivatives in
\(\partial_y\mathcal D(1,y)\). As an independent check, we used
NumPy and SciPy to evaluate \(\mathcal D\) and its derivatives at
sample points.

\paragraph{The interior for \(y\ge2\).}
For \(y\ge2\), the Bessel integral \eqref{eq:bessel-expectation} gives
\(4\pi<64e^{\kappa y}u_1<13\). For \(v_1\), the Green integral at \(y=2\) gives
\(64^2e^{2\kappa}v_1(2)<28\). The term \(2u_0u_1\) and the remaining
convolution in \eqref{eq:cusp-source-convolution} give
\(64^2e^{\kappa y}S_1\le26(64u_0)+1\).
Hence \(v_{1,\mathrm{up}}=(15+10.5\sqrt y)e^{-\kappa y}/64^2\) exceeds \(v_1\) at
\(y=2\) and satisfies
\be
 64^2e^{\kappa y}L_1v_{1,\mathrm{up}}
 =180+10.5\bigl(\tfrac{49}4+\kappa y\bigr)\sqrt y
 \ge64^2e^{\kappa y}S_1 ,
\ee
since \(10.5\kappa>26(64a)\) and \(180>26(64b)/\sqrt2+1\).

For all \(n\ge1\) and \(y\ge1\), \eqref{eq:cusp-source-convolution}
gives \(64^2S_n\le800n^3y^3e^{-\kappa ny}\).
Since \(L_n(y^2e^{-\kappa ny})=(10y^2+4\kappa ny^3)e^{-\kappa ny}\)
and \(160\kappa>800\), a second comparison gives
\be
 v_n(y)\le v_n(1)e^{-\kappa n(y-1)}
             +\frac{40}{64^2}n^2y^2e^{-\kappa ny},\qquad y\ge1 .
 \label{eq:mode-comparison-height-one}
\ee
In both comparisons, adding \(\epsilon y^4\) to the upper bound makes
it dominate \(v_n=O(y^3)\) at infinity and increases its image under
\(L_n\) by \(\epsilon(\kappa n)^2y^6\). Applying the minimum principle and taking \(\epsilon\to0^+\) gives
\(v_1(y)\le v_{1,\mathrm{up}}(y)\) for \(y\ge2\) and the bound
\eqref{eq:mode-comparison-height-one} for \(y\ge1\).

Positivity of \(\mathcal F_6\) gives \(v_n(1)\le v_0(1)\le P(1)+C<22/64^2\).
Summing \eqref{eq:fourier-source} and \eqref{eq:mode-comparison-height-one}
therefore gives
\be
 \sum_{n\ge2}n^2u_n=O(e^{-2\kappa y}),\qquad
 \sum_{n\ge2}n^2v_n=O(y^2e^{-2\kappa y}),\qquad y\to\infty .
 \label{eq:cusp-higher-mode-decay}
\ee
For \(y\ge2\), the Eisenstein bound \(64u_n\le25\sqrt n\,e^{-\kappa ny}\)
and \(|U_{n-1}|\le n\) bound the higher harmonics of
\(64e^{\kappa y}D_{\mathcal F_0}\) in absolute value by
\(25\sum_{n\ge2}n^3e^{-2\kappa(n-1)}<0.001\).
For \(64^2e^{\kappa y}D_{\mathcal F_6}\) the corresponding bound is
\(0.5\) by \eqref{eq:weak-coupling-mode-sums}, using \(64^2v_2(1)<0.001\)
from the Green integral. Including the first harmonics gives
\be
 e^{\kappa y}D_{\mathcal F_0}>\frac{12.55}{64},\qquad
 e^{\kappa y}D_{\mathcal F_6}<\frac{15.5+10.5\sqrt y}{64^2}.
\ee

By \(|v_n'|\le(\kappa n+4/y)v_n\) and \eqref{eq:weak-coupling-mode-sums},
\(2\sum_{n\ge1}|v_n'|<0.86/64^2\). Together with \(v_0'\ge P'-3C/y^4\)
and \eqref{eq:eisenstein-derivative-bound}, this gives
\begin{align}
 64^2\partial_y\mathcal F_6
 &\ge 64^2\left(\frac{a^2y^2}{2}+\frac{ab}{6}
              -\frac{b^2}{10y^2}-\frac{3C}{y^4}\right)-0.86
 >2.88y^2, \notag \\
 64\,\partial_y\mathcal F_0
 &\le 64\left(\frac{3a}{2}\sqrt y-\frac{b}{2y^{3/2}}\right)+0.002
 <\sqrt y\left(3.62-\frac{3.28}{y^2}\right).
\end{align}
In the first line \(64^2a^2/2>2.88\), and the remainder is at least
\(64^2(ab/6-b^2/40)-0.075-0.86>0.60\) since \(64^2 C<2/5\).
As \(\partial_y\mathcal F_0>0\), \eqref{eq:reduced-jacobian} now gives
\be
 64^3\frac{e^{\kappa y}\mathcal D}{y^2}
 >12.55(2.88)-
 \left(\frac{15.5}{\sqrt y}+10.5\right)
 \left(\frac{3.62}{y}-\frac{3.28}{y^3}\right)>6 .
 \label{eq:cusp-jacobian-bound}
\ee
Both factors in the product are positive and decreasing for \(y\ge2\),
so the lower bound is smallest at \(y=2\), where it exceeds \(6.09\).

\subsection{The allowed region near the images of
\texorpdfstring{\(i\) and \(\omega\)}{i and omega}}
\label{app:localjets}

\paragraph*{The saddle and the boundary slopes at \(i\).}
Since \(Q_x(i)=0\), taking \(x\to0^+\) at \(y=1\) in
\eqref{eq:first-ratio-mode-bound} and using the last row of
Table~\ref{tab:jacobian-bounds} gives
\be
 -\frac{\mathcal F_0(i)^2 Q_{xx}(i)}{8\pi^2}
 =\lim_{x\to0^+}
   \frac{-\mathcal F_0(x+i)^2 Q_x(x+i)}{4\pi\sin(2\pi x)}
 \ge \frac{0.00213}{64^2}.
 \label{eq:ratio-axion-curvature-i}
\ee
Thus \(Q_{xx}(i)<0\), \(Q_{yy}(i)=\Delta Q(i)-Q_{xx}(i)>0\) by
\eqref{eq:elliptictrace}, and \(Q_{xy}(i)=0\) by reflection.

Both gradients vanish at \(i\), where the unit arc is horizontal.
The limiting slope \(d\mathcal F_0/dQ\) along each edge is therefore
the ratio of the second derivatives in its tangent direction. Differentiating
\eqref{eq:jacobian-normalizations} at \(i\), where \(\mathcal D(1,1)=0\)
and both Hessians are diagonal, gives
\begin{align}
 \left.\partial_x\partial_y
 \frac{\partial(Q,\mathcal F_0)}{\partial(x,y)}\right|_{i}
 &=Q_{xx}\,\partial_y^2\mathcal F_0-Q_{yy}\,\partial_x^2\mathcal F_0 \notag \\
 &=\frac{8\pi^2}{\mathcal F_0(i)^2}\,\partial_y\mathcal D(1,1)>0
 \label{eq:i-hessian-determinant}
\end{align}
by Table~\ref{tab:jacobian-bounds}. Since \(Q_{xx}Q_{yy}<0\),
\be
 A_{\max}'(Q(i)^-)
 =\frac{\partial_x^2\mathcal F_0(i)}{Q_{xx}(i)}
 >
 \frac{\partial_y^2\mathcal F_0(i)}{Q_{yy}(i)}
 =A_{\max}'(Q(i)^+)>0 .
 \label{eq:i-boundary-slopes}
\ee
The same interval calculation as in Table~\ref{tab:jacobian-bounds}
gives \(2.62<A_{\max}'(Q(i)^-)<2.77\) and
\(2.06<A_{\max}'(Q(i)^+)<2.11\).

\paragraph*{Separation of the boundary curves at \(\omega\).}
Near \(p=\omega+1=1/2+ih\), write \(u=1/2-x=\rho\sin\psi\) and
\(v=y-h=\rho\cos\psi\), with \(\psi\) measured from the vertical edge.
The squared hyperbolic distance to \(p\) is \(\rho^2/h^2+O(\rho^3)\).
By isotropy and \eqref{eq:elliptictrace},
\be
 Q=Q(\omega)+\alpha_{\mathrm e}\rho^2+O(\rho^3),\qquad
 \alpha_{\mathrm e}=\frac{\Delta Q(p)}{4h^2}
 =\frac{(21/2)Q(\omega)-1}{4h^2}>0 .
 \label{eq:omega-quadratic}
\ee
The two branches share the tangent \eqref{eq:omega-tangent-slope}.
To find their separation at fixed \(Q\), we expand the Jacobian near
\(p\). At height \(h+v\), the unit arc has \(u_a=\sqrt3\,v+O(v^2)\), so
\(c-c_a=2\pi^2(u^2-3v^2)+O(\rho^3)\) since \(c=-\cos(2\pi u)\).
Expanding from \(\mathcal D(c_a,h+v)=0\) gives
\(\mathcal D=d_p(c-c_a)+O(\rho^3)\), with
\(d_p=\partial_c\mathcal D(-1,h)<0\) by Table~\ref{tab:jacobian-bounds}.
Thus \eqref{eq:jacobian-normalizations} gives
\be
 \frac{\partial(Q,\mathcal F_0)}{\partial(x,y)}
 =-\frac{16\pi^4d_p}{\mathcal F_0(p)^2}\,\rho^3\sin(3\psi)+O(\rho^4),
 \label{eq:omega-jacobian-leading}
\ee
using \(u(u^2-3v^2)=-\rho^3\sin(3\psi)\).

At fixed \(Q=Q(\omega)+\delta\), \(0<\delta\ll1\),
\(\rho=\sqrt{\delta/\alpha_{\mathrm e}}+O(\delta)\) and
\(Q_\rho=2\alpha_{\mathrm e}\rho+O(\rho^2)\). Since
\(\partial(x,y)/\partial(\rho,\psi)=\rho\), the angular derivative of \(\mathcal F_0\)
at fixed \(Q\) is \((\rho/Q_\rho)\,\partial(Q,\mathcal F_0)/\partial(x,y)\).
Integrating from the vertical edge (\(A_{\min}\), \(\psi=0\)) to the
unit arc (\(A_{\max}\), \(\psi=\pi/3+O(\rho)\)), with
\(\int_0^{\pi/3}\sin(3\psi)\,d\psi=2/3\), gives
\begin{align}
 A_{\max}(Q(\omega)+\delta)-A_{\min}(Q(\omega)+\delta)
 &=C_\omega\delta^{3/2}+O(\delta^2), \notag \\
 C_\omega&=-\frac{16\pi^4d_p}
   {3\mathcal F_0(p)^2\alpha_{\mathrm e}^{5/2}}>0 .
 \label{eq:omega-width-coefficient}
\end{align}
To evaluate \(d_p\), use \(\partial_c g_y=2(D_g)_y\)
from the cosine series. Since both couplings are stationary at \(p\),
differentiating \eqref{eq:reduced-jacobian} gives
\be
 d_p=2\bigl[D_{\mathcal F_0}(D_{\mathcal F_6})_y
           -D_{\mathcal F_6}(D_{\mathcal F_0})_y\bigr]_p .
 \label{eq:elliptic-jacobian-coefficient}
\ee
Here the bracket is evaluated at \((c,y)=(-1,h)\). The same interval estimates
used for the slopes at \(i\) give
\(8.14<C_\omega<12.68\).

\subsection{Error bounds for the Fourier integrals}
\label{app:interval-estimates}

Here we derive the error estimates used in Table~\ref{tab:jacobian-bounds}.
For \(1\le n\le12\), we evaluate \(v_n\) and \(v_n'\) using the Green
integrals \eqref{eq:verify-green}. In the source \(S_n\), we sum the
infinite series in \eqref{eq:fourier-source} through \(j=200\) and
bound the remaining terms analytically. We write \(k_n=2\pi n\).

\paragraph{The Eisenstein modes and the Green kernel.}
Set \(z=k_nt\) and \(\eta=1/(2z)\). With the weighted average
\(\langle f(u)\rangle=\Gamma(3/2)^{-1}\int_0^\infty
f(u)u^{1/2}e^{-u}\,du\), the integral representation of \(K_1\)
gives \cite{DLMF}
\be
 u_n(t)=\frac{\pi}{16}\sqrt n\,\sigma_{-2}(n)e^{-z} B_+(\eta),\qquad
 B_+(\eta)=\bigl\langle\sqrt{1+\eta u}\bigr\rangle.
 \label{eq:bessel-expectation}
\ee
For \(z\ge3\), the quartic and cubic Taylor polynomials bound
\(\sqrt{1+v}\) from below and above, respectively, for \(v\ge0\). Since \(\langle u^j\rangle=(3/2)_j\),
\be
 0\le B_+(\eta)-
 \left(1+\tfrac34\eta-\tfrac{15}{32}\eta^2
             +\tfrac{105}{128}\eta^3-\tfrac{4725}{2048}\eta^4\right)
 \le\tfrac{4725}{2048}\eta^4 .
 \label{eq:bessel-moment-enclosure}
\ee
We also used the linear and quadratic Taylor bounds, keeping the
tighter bound on each side. For \(z<3\), the four-point Gaussian
quadrature rule gives an upper bound on \(B_+(\eta)\), since the eighth
derivative of
\(\sqrt{1+\eta u}\) with respect to \(u\) is negative. The four-point
Gauss--Radau rule with a node at \(u=0\) gives a lower bound, since
the seventh derivative is positive.

For \(B_-(\eta)=\bigl\langle(1+\eta u)^{-1/2}\bigr\rangle\), the derivative signs
reverse, so the Gaussian rule gives a lower bound and the Gauss--Radau
rule an upper bound. Since
\(2\eta B_+'=B_+-B_-\) and \(\eta'=-\eta/t\),
\be
 \frac{u_n'(t)}{u_n(t)}=-k_n-\frac{1-B_-/B_+}{2t}.
 \label{eq:bessel-moment-derivative}
\ee
With \(v=\eta u\), \(m_1=\langle v\rangle=3\eta/2\) and
\(m_2=\langle v^2\rangle=15\eta^2/4\), the inequalities
\(1-v/2\le(1+v)^{-1/2}\le1\) give
\(m_1-m_2/2\le B_+-B_-\le m_1\). Since \(1\le B_+\le1+m_1/2\), we also
have \((m_1-m_2/2)/(1+m_1/2)\le1-B_-/B_+\le m_1\) when \(m_1>m_2/2\).

The homogeneous solutions in \eqref{eq:verify-green} are
\begin{align}
  \phi_n(t)&=\frac{\sqrt t\,(z/2)^{7/2}}{\Gamma(9/2)}
             \sum_{j=0}^\infty\frac{(z^2/4)^j}{j!(9/2)_j}, \notag \\
  \chi_n(t)&=\frac{e^{-z}}{2\sqrt n}\left(1+\frac6z+\frac{15}{z^2}+
                                             \frac{15}{z^3}\right).
 \label{eq:green-bessel-solutions}
\end{align}
For \(n\le12\), \(t\le4\) and \(j\ge350\), the successive-term ratio in
\(\phi_n\) is \(z^2/[4(j+1)(j+9/2)]<1/5\). Truncating at \(j=350\)
therefore incurs at most one quarter of the last retained term.

In double precision we rounded lower bounds down and upper bounds up,
including for square roots. We bounded exponentials and cosines by
Taylor expansion. To bound \(\pi\), we used the alternating series for
each arctangent in \(\pi=16\arctan(1/5)-4\arctan(1/239)\).
We bounded the tail of \(\zeta(3)\) after \(10^4\) terms by the integral
test. We used Python's \texttt{fractions} module to check the rational
inequalities in the remainder and cusp estimates, including those in
Appendix~\ref{app:ratio-dilaton}.

\paragraph{The Green integrals for the retained modes.}
We set \(d=1/50\) and divided \([d,4]\) into subintervals \([l,r]\)
of width \(1/6000\). On each interval \(\phi_n\) increases and \(\chi_n,u_n\)
decrease, so their endpoint values give both bounds. We bounded the two
terms of \(u_0\) separately. Since every term
in \eqref{eq:fourier-source} is positive, these bounds give upper and
lower sums for both Green integrals, with weight
\(\int_l^r dt/t^2=(r-l)/(lr)\) on each interval.
For \(j\ge201\) and \(t\ge d\), \eqref{eq:bessel-expectation} gives
\(u_j(t)\le(27/64)\sqrt j\,e^{-2\pi jt}\). With
\(r_d=0.78>e^{-4\pi d}\) and \(\sqrt{j(j+n)}\le j+n/2\), we obtain
\be
 2\cdot64^2\sum_{j>200}u_j u_{j+n}
 \le 2\cdot27^2e^{-k_nt}r_d^{201}
 \left(\frac{207}{1-r_d}+\frac{r_d}{(1-r_d)^2}\right)
 <3\times10^{-16}e^{-k_nt}.
 \label{eq:convolution-tail}
\ee
We allowed \(10^{-14}e^{-k_nt}/64^2\) for this truncation in \(S_n\).

Write \(v_n(y)=\chi_n(y)\mathcal I_n^{<}(y)+\phi_n(y)\mathcal I_n^{>}(y)\), with integrals
\(\mathcal I_n^{<},\mathcal I_n^{>}\) over \((0,y)\) and \((y,\infty)\) as in
\eqref{eq:verify-green}. At the lower endpoint,
\be
 (E_3)_n(d)=\frac{\pi^3 n^2\sigma_{-5}(n)}{2\zeta(6)}
             e^{-k_nd}\left(1+\frac{3}{k_nd}+\frac{3}{(k_nd)^2}\right).
 \label{eq:eisenstein-three-mode}
\ee
The comparison in Appendix~\ref{app:fourier-modes} bounds the
difference between \(v_n(d)\) and \((a^2/6)(E_3)_n(d)\). A second
upper bound follows by averaging
\(6\mathcal F_6\le\mathcal F_0^2\le a^2E_3+(11/32)\mathcal F_0\).
Together these give
\begin{align}
 \left|v_n(d)-\tfrac{a^2}{6}(E_3)_n(d)\right|
 &\le\tfrac{11}{360}u_0(d), \notag\\
 6v_n(d)&\le6v_0(d)
 \le a^2(d^3+c_{E_3}d^{-2})+\tfrac{11}{32}u_0(d).
 \label{eq:green-lower-endpoint-bounds}
\end{align}
Here \(d^3+c_{E_3}d^{-2}\) is the zero mode of \(E_3\), with
\(c_{E_3}=3\pi\zeta(5)/(8\zeta(6))<1.3\) by the integral test.
For \(t\ge4\), \eqref{eq:cusp-source-convolution} gives
\(S_n(t)\le(25/128)n^3t^3e^{-k_nt}\), and
\eqref{eq:green-bessel-solutions} gives \(\chi_n(t)\le\chi_n(4)e^{-k_n(t-4)}\). Thus
\be
  0\le \mathcal I_n^{>}(4)=\int_4^\infty \chi_n(t)S_n(t)\,\frac{dt}{t^2}
    \le \frac{25}{128}n^3\chi_n(4)e^{-4k_n}
       \left(\frac{4}{2k_n}+\frac{1}{(2k_n)^2}\right).
 \label{eq:green-upper-tail}
\ee
Adding the integral over \([d,4]\) bounds \(\mathcal I_n^{>}(d)\). Substituting
this interval and \eqref{eq:green-lower-endpoint-bounds} into
\(\mathcal I_n^{<}(d)=[v_n(d)-\phi_n(d)\mathcal I_n^{>}(d)]/\chi_n(d)\) bounds the lower
integral, which is nonnegative. For \(v_n'\), the same two Green
contributions are multiplied by \(\chi_n'/\chi_n\) and
\(\phi_n'/\phi_n\), respectively, as in \eqref{eq:verify-green}.

\paragraph{The constant mode.}
Equation~\eqref{eq:zero-mode-green} gives
\be
 0\le P+C/y^3-v_0=\frac1{7y^3}\int_y^\infty
       t^2 S_*(t)\,[1-(y/t)^7]\,dt .
 \label{eq:zero-mode-tail}
\ee
For \(t\ge0.865\), \(u_1\le(13.5/64)e^{-2\pi t}\) and
\(u_j\le(25/64)\sqrt j\,e^{-2\pi jt}\) for \(j\ge2\), so
\(S_*=2\sum_{j\ge1}u_j^2\le(366/64^2)e^{-4\pi t}\).
With \(z_0=4\pi y\), \eqref{eq:zero-mode-tail} is bounded by
\(366e^{-z_0}(z_0^{-1}+2z_0^{-2}+2z_0^{-3})/(7\cdot64^2)
<0.00015/64^2\) for \(y\ge0.865\). Differentiating gives
\begin{align}
 0\le v_0'-(P'-3C/y^4)
 &=\frac{1}{7y^4}\int_y^\infty t^2 S_*(t)
       \bigl[3+4(y/t)^7\bigr]\,dt \notag \\
 &\le\frac{366e^{-z_0}}{7\cdot64^2 y}
                  (7z_0^{-1}+6z_0^{-2}+6z_0^{-3}).
 \label{eq:zero-mode-derivative-tail}
\end{align}
For the first two rows of Table~\ref{tab:jacobian-bounds}, we used
the looser bound with \(450\) in place of \(366\).

\paragraph{The modes above the Fourier cutoff.}
For \(t\ge1/4\), \eqref{eq:eisenstein-cusp-remainder} gives
\(\mathcal F_0(x+it)\le at^{3/2}+at^{-3/2}+bt^{-1/2}
\le(35/64)(1+t)^{3/2}\), since \(t^{-3/2}\le8\), \(t^{-1/2}\le2\)
and \(64(9a+2b)<35\). At fixed \(t\), continue \(x\) to \(x+i\xi\),
\(|\xi|\le\lambda t\), \(\lambda=4/5\). The real part of
\((m(x+i\xi)+\ell)^2+(mt)^2\) is at least
\((1-\lambda^2)[(mx+\ell)^2+(mt)^2]\). The continued lattice sum
thus converges in this strip and has modulus at most
\((1-\lambda^2)^{-3/2}\mathcal F_0(x+it)\).
Shifting the Fourier contour for \(S_n\) to \(\xi=-\lambda t\)
introduces \(e^{-\lambda k_nt}\). With \(V=(1+t)^3e^{-\lambda k_nt}\),
\begin{align}
  \frac{S_n(t)}{V}
    &\le (1-\lambda^2)^{-3}(35/64)^2\le 30000/64^2, \notag \\
  \frac{L_n V}{V}
    &=12+(1-\lambda^2)k_n^2t^2+\frac{6\lambda k_n t^2}{1+t}
                              -\frac{6t^2}{(1+t)^2}\ge6 .
 \label{eq:fourier-source-barrier}
\end{align}
Thus \(5000V/64^2\) is a supersolution. Adding
\(200e^{-k_n(t-1/4)}/64^2\) makes it exceed \(v_n\) at \(t=1/4\),
where \(v_n(1/4)\le v_0(1/4)\le P(1/4)+4^3C<28/64^2\).
Adding \(\epsilon t^4\) at infinity, where \(v_n=O(t^3)\), and taking
\(\epsilon\to0^+\) after comparison gives \eqref{eq:mode-tail-bounds}
for \(v_n\). For its derivative, the same positive Green integrals
multiply \(\chi_n',\phi_n'\) in \eqref{eq:verify-green}.
Equation~\eqref{eq:green-bessel-solutions} gives
\(|\chi_n'/\chi_n|\le k_n+3/t\), and
\(I_{7/2}(z)/z^{7/2}\propto\int_{-1}^1e^{zv}(1-v^2)^3\,dv\) gives
\(|\phi_n'/\phi_n|\le k_n+4/t\). Hence \(|v_n'|\le(k_n+4/t)v_n\).

Throughout \(0.865\le y\le2+1/6000\) we have \((1+y)^3<28\), and \(e^{-\kappa(y-1/4)},e^{-\lambda\kappa y},e^{-\kappa y}\)
are below \(0.022,0.014,0.005\), respectively. The ratio of successive
terms in the series below is largest at \(n=m\), so
\be
 \sum_{n\ge m}n^j s^n\le
 \frac{m^js^m}{1-s(1+1/m)^j},\qquad s(1+1/m)^j<1.
 \label{eq:geometric-tail-bound}
\ee
At \(m=13\) this gives \(\sum_{n>12}n^2 v_n<10^{-13}/64^2\) and
\(\sum_{n>12}n^2 S_n<5\times10^{-13}/64^2\). Since \(0<q\le1/6\),
the omitted contribution to \(A_1\) is below \(10^{-6}/64^2\).

\paragraph{The Jacobian near the elliptic points.}
To bound \(\partial_c\mathcal D\), we combined products of the
retained modes at each frequency before taking absolute values.
Using \(2\sin(k\vartheta)\cos(m\vartheta)=\sin((k+m)\vartheta)+\sin((k-m)\vartheta)\),
the coefficient of \(U_{j-1}(c)\), \(1\le j\le24\), is
\begin{align}
 \gamma_j={}&j(u_jv_0'-v_ju_0')
       +\sum_{k+m=j} k(u_kv_m'-v_ku_m') \notag \\
       &+\sum_{|k-m|=j}\operatorname{sgn}(k-m)\,
                              k(u_kv_m'-v_ku_m').
 \label{eq:jacobian-harmonic-coefficients}
\end{align}
Here \(1\le k,m\le12\) and the first term vanishes for \(j>12\).
Let \(T_n\) denote the Chebyshev polynomial defined by
\(T_n(\cos\vartheta)=\cos(n\vartheta)\).
Using \(|U_{n-1}|\le n\), \(|U'_{n-1}|\le n(n^2-1)/3\),
\(|T'_n|\le n^2\) and the \(n^4\) tails following
\eqref{eq:mode-tail-bounds}, we bound each factor in \(\partial_c\mathcal D\) on
\(h\le y\le1.02\). After multiplication by \(64\) for \(u\) or by
\(64^2\) for \(v\), the retained part has absolute value below
\(100\) and the tail below \(\epsilon=2\times10^{-13}\). The four products
in \(64^3\partial_c\mathcal D\) thus incur at most
\(4(200\epsilon+\epsilon^2)<10^{-8}\).

To bound \(\mathcal D\) in the interior and \(\partial_y\mathcal D\)
on the imaginary axis, we allowed truncation errors of \(10^{-8}/64\)
in the Fourier sums for \(\mathcal F_0\) and its derivatives, and
\(10^{-8}/64^2\) in those for \(\mathcal F_6\) and its derivatives.
The mode equations give \(u_n''=(k_n^2+3/(4y^2))u_n\) and
\(v_n''=(k_n^2+12/y^2)v_n-S_n/y^2\). Together with the bounds on
the \(n^2\)-weighted tails above, these give
\(2\sum_{n>12}|v_n''|<1.3\times10^{-11}/64^2\).
For the direct bound on \(\mathcal D\) in Table~\ref{tab:jacobian-bounds},
we divided \(0\le\vartheta=\kappa x\le\pi\) into 96 equal intervals
and bounded each cosine by its minimum and maximum on each interval.
The identity
\(U_{n-1}(\cos\vartheta)=\sum_{j=0}^{n-1}\cos[(n-1-2j)\vartheta]\)
then gives the corresponding bounds on \(U_{n-1}(\cos\vartheta)\).

At \(p=1/2+ih\), a second bound on \(\partial_c\mathcal D(-1,h)\)
follows from \eqref{eq:elliptic-jacobian-coefficient}. For
\(g=\mathcal F_0,\mathcal F_6\), differentiating
\(g_x=-4\pi\sin(2\pi x)D_g\) gives \(g_{xx}(p)=8\pi^2D_g(-1,h)\).
Hessian isotropy gives \(\Delta g(p)=2h^2g_{xx}(p)=16\pi^2h^2D_g(-1,h)\).
Using \(g_y(p)=0\) to eliminate \(g_1'(h)\) from
\((D_g)_y(-1,h)=\sum_{n\ge1}(-1)^{n-1}n^2g_n'(h)\) gives
\be
 (D_g)_y(-1,h)=\tfrac12g_0'(h)+
       \sum_{n\ge2}(-1)^{n-1}(n^2-1)g_n'(h).
 \label{eq:elliptic-mode-derivative}
\ee

\paragraph{Fourier sums at weak coupling.}
For \(t\ge1\), insert \(u_0\le(9/64)t^{3/2}\) and
\(u_n\le(25/64)\sqrt n\,e^{-k_nt}\) in \eqref{eq:fourier-source}.
With \(\sqrt{j(n-j)}\le n/2\) and \(\sqrt{j(j+n)}\le j+n/2\),
\begin{align}
 64^2e^{k_nt} S_n(t)
 &\le 450 t^{3/2}\sqrt n+\tfrac{625}{2}n(n-1)
       +1250\sum_{j\ge1}(j+n/2)e^{-4\pi jt} \notag \\
 &\le 450t^{3/2}\sqrt n+\tfrac{625}{2}n(n-1)+n
 <800n^3t^3 .
 \label{eq:cusp-source-convolution}
\end{align}
For \(y\ge2\), \eqref{eq:mode-comparison-height-one},
\(r=0.0019>e^{-2\pi}\) and \(64^2v_2(1)<0.001\) give
\begin{align}
  64^2 e^{\kappa y}\sum_{n\ge2}n^2 v_n
 &\le4(0.001)+22\sum_{n\ge3}n^2r^{n-2}
             +160\sum_{n\ge2}n^4r^{2(n-1)}<\tfrac12 , \notag \\
 2\cdot64^2\sum_{n\ge1}(\kappa n+7/y)v_n
 &<20\sum_{n\ge1}n[22r^n+160n^2r^{2n}]<0.86 .
 \label{eq:weak-coupling-mode-sums}
\end{align}
For \(s=r^2\), \eqref{eq:bessel-moment-derivative} gives
\be
 2\sum_{n\ge1}|u_n'|\le(50/64)(44/7+1/4)
                       \frac{s(1+s)}{(1-s)^3}<0.002/64 .
 \label{eq:eisenstein-derivative-bound}
\ee
Writing \(u_{\mathrm{osc}}=\mathcal F_0-u_0\), we likewise obtain
\(|\partial_y u_{\mathrm{osc}}|+3|u_{\mathrm{osc}}|/(2y)\le(365/64)\sum_{n\ge1}n^2e^{-k_ny}\).
Since \(y^{3/2}e^{-k_ny}\le3s^n\) and \(\mathcal F_0<(4.4/64)y^{3/2}\),
the error used in Appendix~\ref{app:ratio-dilaton} is bounded by
\be
 \frac{\mathcal F_0}{3}\left(|\partial_y u_{\mathrm{osc}}|+\frac{3|u_{\mathrm{osc}}|}{2y}\right)
 \le \frac{4.4\cdot365}{64^2}\frac{s(1+s)}{(1-s)^3}
 <\frac{0.006}{64^2}.
 \label{eq:cusp-log-derivative-error}
\ee

\subsection{Couplings at the symmetry points and a numerical example}
\label{app:example}

We evaluated \(\mathcal F_0\), \(\mathcal F_6\) and \(Q\) at the two
symmetry points by Fourier summation with NumPy and SciPy. We checked
the values of \(\mathcal F_0(i)\) and \(\mathcal F_0(\omega)\) independently
by evaluating the lattice sum with \texttt{mpmath}. The last column of Table~\ref{tab:symmetry-point-couplings} gives independent
bounds on \(Q\) from the C++ interval calculation described in
Appendix~\ref{app:interval-estimates}.

\begin{table}[htbp]\centering\small
\begin{tabular}{@{}lrrrl@{}}\toprule
\(\tau\) & \(\mathcal F_0\) & \(\mathcal F_6\) & \(Q\) & Bounds on \(Q\)\\\midrule
\(\omega\) & \(0.13894914\) & \(0.0019215583\) & \(0.09952721\) & \((0.09948,\,0.09958)\)\\
\(i\) & \(0.14115034\) & \(0.0020002066\) & \(0.10039475\) & \((0.10036,\,0.10043)\)\\\bottomrule
\end{tabular}
\caption{Couplings and their ratio at \(i\) and \(\omega\).}
\label{tab:symmetry-point-couplings}
\end{table}

For Fig.~\ref{fig:chamber-image}, we used the same Fourier calculation,
retaining the zero mode and the first twelve harmonics along the unit
arc and the two vertical edges. Before integration we subtracted the
diagonal contribution \(a^2E_3\) from the source \(\mathcal F_0^2\),
where \(E_3\) is the normalized Eisenstein series in
\eqref{eq:eisenstein-normalized} at \(\nu=3\). Since
\((12-\Delta)E_3=6E_3\), we added \(a^2E_3/6\) back to the solution.
The curves in the \((Q,\mathcal F_0)\) plane join successive points
on each edge by straight segments.

\paragraph*{Determining the background.}
Take \(A=0.16328259796875\) and \(Q=0.11\) as exact inputs, so
\(\mathcal F_6=0.11A^2\simeq0.0029327327\). Using SciPy to solve
first \(\mathcal F_0(x+iy_A(x))=A\) for the height and then
\(Q(x+iy_A(x))=0.11\) for the axion gives
\(C_0=x\simeq0.2500\), \(y\simeq1.723048\), and \(g_s=1/y\simeq0.58037\)
in the half-domain.
At this \(A\), the endpoint values of \(Q\) are approximately
\(0.10999599\) at \(x=0\) and \(0.11000400\) at \(x=1/2\).
Throughout this level curve, \(Q\) therefore rounds to
\(0.11000\) at five decimal places.

\section{Monotonicity and weak-coupling asymptotics of \texorpdfstring{\(Q\)}{Q}}
\label{app:axion-response}

In this appendix, we show that the ratio \(Q=\mathcal F_6/\mathcal F_0^2\)
increases strictly with \(y\) at fixed axion. Near the cusp we determine
its leading axion dependence at fixed \(y\) and the leading term in the
Jacobian of \((Q,\mathcal F_0)\) with respect to \((x,y)\).

\subsection{The ratio along the unit arc and at fixed axion}
\label{app:ratio-dilaton}

At a point \(\tau=x+iy\), set \(q=Q(\tau)\), \(\vartheta=\kappa x\),
and \(c=\cos\vartheta\).
Treating \(q\) as a constant, the partial derivative
\(\partial_x(\mathcal F_6-q\mathcal F_0^2)\) at that point equals
\(\mathcal F_0^2Q_x\).
Since \(|U_{n-1}(c)|\le n\),
\be
 -\frac{\mathcal F_0^2 Q_x}{4\pi\sin\vartheta}
 =\sum_{n\ge1}n(v_n-qS_n)U_{n-1}(c)
 \ge v_1-qS_1-\sum_{n\ge2}n^2|v_n-qS_n|
 \equiv A_1 .
 \label{eq:first-ratio-mode-bound}
\ee
The Fourier sum extends the quotient continuously to the vertical edges.
On each height interval, the zero modes and the absolute sums of the
nonzero modes of \(\mathcal F_0\) and \(\mathcal F_6\) enclose \(q\)
uniformly in \(x\). Substituting these bounds in
\eqref{eq:first-ratio-mode-bound} gives \(64^2 A_1>0.00213\) for \(h\le y\le1.2\)
(Table~\ref{tab:jacobian-bounds}). In particular, \(Q_x<0\) on the
open unit arc. There \(xQ_x+yQ_y=0\) by reflection, so the derivative
along the arc is \(dQ/dx=Q_x/y^2<0\).

To bound \(Q_y\) on this strip, note that
\(u_n/u_1\le\zeta(2)\sqrt n\,e^{-(n-1)\kappa y}\) by
\eqref{eq:bessel-expectation}. Since \(e^{-\kappa y}<1/200\) for \(y\ge h\),
\(D_{\mathcal F_0}/u_1\ge1-\zeta(2)\sum_{n\ge2}n^3/200^{n-1}>0\).
The quotient rule and \eqref{eq:reduced-jacobian} give
\be
 \mathcal F_0^2D_{\mathcal F_0}Q_y
 =\mathcal D+
 \left(-\frac{\mathcal F_0^2Q_x}{4\pi\sin\vartheta}\right)\partial_y\mathcal F_0 .
 \label{eq:edge-ratio-height}
\ee
Appendix~\ref{app:jacobian-sign} gives \(\mathcal D\ge0\) throughout
the closed half-domain. On \(\sqrt{1-x^2}\le y\le1.2\),
\(\partial_y\mathcal F_0>0\) except at the two elliptic points.
The second term in \eqref{eq:edge-ratio-height} therefore gives
\(Q_y>0\) away from these points, including on the open edges.
At \(i\) and \(\omega+1\), \(Q_y=0\) by stationarity.

For \(1.2\le y\le2\), we bound
\(\mathcal F_0^3Q_y=\mathcal F_0\partial_y\mathcal F_6
-2\mathcal F_6\partial_y\mathcal F_0\) directly. Positivity of the
Fourier coefficients gives \(|\mathcal F_0-u_0|\le2\sum_{n\ge1}u_n\) and
\(|\mathcal F_6-v_0|\le2\sum_{n\ge1}v_n\).
For \(v_0\) we use \(0\le P+C/y^3-v_0\le0.00044/64^2\),
which follows from \eqref{eq:zero-mode-tail}, with \(P\) given by
\eqref{eq:zero-mode-particular} and \(C=\zeta(6)/27648\).
For the derivatives we use
\begin{align}
 \partial_y\mathcal F_6
 &\ge P'-3C/y^4-2\sum_{n\ge1}(\kappa n+4/y)v_n, \notag \\
 \partial_y\mathcal F_0
 &\le u_0'+2\sum_{n\ge1}(\kappa n+1/(2y))u_n .
 \label{eq:height-cell-derivatives}
\end{align}
Using the interval arithmetic of Appendix~\ref{app:interval-estimates}
on height intervals of length \(1/6000\) gives \(64^3\mathcal F_0^3Q_y>3.5947\)
uniformly in \(x\).

For \(y\ge2\), write \(\mathcal F_0^2Q_y=\partial_y\mathcal F_6-
2\mathcal F_6\partial_y\log\mathcal F_0\). The terms from \(P\) and
\(u_0\) give \(P'-2Pu_0'/u_0=(ab/15)(5ay^2-b)/(ay^2+b)>2.6/64^2\).
The remaining zero-mode contribution is at least \(-6C/y^4>-0.15/64^2\),
since \(0\le v_0-P\le C/y^3\), \(v_0'-P'\ge-3C/y^4\)
and \(0<u_0'/u_0\le3/(2y)\). The nonzero \(v_n\) in
\(\partial_y\mathcal F_6-2\mathcal F_6 u_0'/u_0\) contribute at most
\(2\sum_{n\ge1}(\kappa n+7/y)v_n<0.86/64^2\) in absolute value
by \eqref{eq:weak-coupling-mode-sums}. Finally, with
\(u_{\mathrm{osc}}=\mathcal F_0-u_0\), the bound \(\mathcal F_6\le\mathcal F_0^2/6\)
and \eqref{eq:cusp-log-derivative-error} give
\be
 2\mathcal F_6\left|\partial_y\log\mathcal F_0-u_0'/u_0\right|
 \le\frac{\mathcal F_0}{3}
       \left(|\partial_y u_{\mathrm{osc}}|+\frac{3}{2y}|u_{\mathrm{osc}}|\right)<\frac{0.006}{64^2}.
\ee
Thus
\be
 64^2\mathcal F_0^2Q_y>2.6-0.15-0.86-0.006>1.5,\qquad y\ge2 .
 \label{eq:ratio-cusp-height-bound}
\ee
Together the three height ranges give, throughout the half-domain
except at \(i\) and \(\omega+1\),
\be
 \partial_y Q>0 .
 \label{eq:ratio-dilaton-sign}
\ee
At fixed \(x\), \(Q\) therefore decreases with \(g_s=1/y\) from its
limit \(1/6\) to its value on the arc. Hence \(Q=q\) determines a unique string coupling precisely for
\(Q(x+i\sqrt{1-x^2})\le q<1/6\).

\subsection{The leading instanton contribution}
\label{app:ratio-instanton}

The charge-one modes at weak coupling are
\be
 u_1=e^{-\kappa y}\left[\frac{\pi}{16}+O(y^{-1})\right],\qquad
 v_1=e^{-\kappa y}\left[\frac{a}{16}\sqrt y+O(1)\right].
 \label{eq:leading-charge-one}
\ee
The first expansion follows from \eqref{eq:first-eisenstein-modes}.
For the second, \eqref{eq:fourier-source} gives
\(S_1=e^{-\kappa y}[(\pi a/8)y^{3/2}+O(y^{1/2})]\), and
\be
 L_1(\sqrt y\,e^{-\kappa y})
 =\left(\kappa y+\tfrac{49}{4}\right)\sqrt y\,e^{-\kappa y}.
 \label{eq:charge-one-operator}
\ee
Matching the source fixes the coefficient \((\pi a/8)/\kappa=a/16\)
\cite{GMV,AM}. The remainder \(r_1=v_1-(a/16)\sqrt y\,e^{-\kappa y}\)
satisfies the same endpoint growth conditions as \(v_1\) and
\(L_1 r_1=O(y^{1/2}e^{-\kappa y})\) at infinity.
In \eqref{eq:verify-green} for \(r_1\), the first integrand is
\(O(t^{-3/2})\) at infinity, so its integral stays bounded.
The second integral is \(O(y^{-3/2}e^{-2\kappa y})\).
Multiplication by \(\chi_1=O(e^{-\kappa y})\) and
\(\phi_1=O(e^{\kappa y})\), respectively, yields \(r_1=O(e^{-\kappa y})\).

By \eqref{eq:cusp-higher-mode-decay} and \(|U_{n-1}|\le n\),
the higher modes contribute \(O(e^{-2\kappa y})\) to \(D_{\mathcal F_0}\)
and \(O(y^2e^{-2\kappa y})\) to \(D_{\mathcal F_6}\), uniformly in \(x\).
Inserting the first harmonics in \(Q_x\) and using
\(\mathcal F_6/\mathcal F_0\sim ay^{3/2}/6\) gives
\be
 \frac{Q_x}{\sin\vartheta}
 =\frac{4\pi}{\mathcal F_0^2}
 \left[2\frac{\mathcal F_6}{\mathcal F_0}u_1-v_1
       +O(y^2e^{-2\kappa y})\right]
 \sim\frac{\pi^2}{12a}\,y^{-3/2}e^{-\kappa y}.
 \label{eq:axion-cusp-harmonic}
\ee
The ratio of \(2(\mathcal F_6/\mathcal F_0)u_1\) to \(v_1\) is
asymptotic to \(\pi y/3\), so \(Q\) increases strictly with \(x\)
at fixed sufficiently large \(y\).

The zero modes and their first derivatives give
\(Q=\tfrac16-(b/6a)y^{-2}+O(y^{-4})\) and
\(Q_y=(b/3a)y^{-3}+O(y^{-5})\). The other modes and their first
derivatives are exponentially small by
Appendices~\ref{app:fourier-modes} and~\ref{app:jacobian-sign}.
Since \(\partial_y\mathcal F_0\sim(3a/2)\sqrt y\) and
\((\partial_x\mathcal F_0)/\sin\vartheta\sim-(\pi^2/4)e^{-\kappa y}\),
\be
 \frac{1}{\sin\vartheta}\frac{\partial(Q,\mathcal F_0)}{\partial(x,y)}
 =\frac{Q_x}{\sin\vartheta}\,\partial_y\mathcal F_0
  -Q_y\,\frac{\partial_x\mathcal F_0}{\sin\vartheta}
 \sim \frac{\pi^2}{8y}\,e^{-\kappa y}.
 \label{eq:jacobian-cusp-asymptotic}
\ee
The second term is \(O(y^{-3}e^{-\kappa y})\). All cusp estimates
are uniform in \(x\), with the sine quotients extended by continuity
to the vertical edges.

\section{Modular deformations of the local \texorpdfstring{\(D^8R^4\)}{D8R4} coupling}
\label{app:unprotected-data}

Let \(G=\mathcal F_8^{(\mu)}\) denote the real local coupling at a fixed
Einstein-frame subtraction scale \(\mu\). By \eqref{eq:response-threshold},
changing the scale from \(\mu\) to \(\mu'\) shifts \(G\) by
\(-\tfrac{\pi^2}{2880}\log(\mu'/\mu)\,\mathcal F_0\).

We construct modular-invariant deformations of \(G\) that preserve the
weak-coupling data and the values \(G(i)\) and \(G(\omega)\), while
independently varying the axion and dilaton curvatures at \(i\) and
the common curvature at \(\omega\).
Normalize the holomorphic Eisenstein series \(E_4^{\rm hol}\) and
\(E_6^{\rm hol}\) to have constant term one, and write
\(\Delta_{\rm mod}=q_\tau\prod_{m\ge1}(1-q_\tau^m)^{24}\), with \(q_\tau=e^{2\pi i\tau}\).
Up to duality, the two Eisenstein series have simple zeros only at
\(\omega,i\), respectively, while \(\Delta_{\rm mod}\) has no zeros in
the upper half-plane \cite{Serre}.
For integer \(N\ge1\), the cusp forms
\(H_i=\Delta_{\rm mod}^N(E_4^{\rm hol})^3\) and
\(H_\omega=\Delta_{\rm mod}^N(E_6^{\rm hol})^2\) have weight
\(k_H=12(N+1)\). Define
\be
 \mathcal N_p(\tau)=\frac{y^{k_H}|H_p(\tau)|^2}
                 {(\operatorname{Im}p)^{k_H}|H_p(p)|^2},
 \qquad h_p(\tau)=\mathcal N_p(\tau)\bigl(\mathcal N_p(\tau)-1\bigr),\qquad p=i,\omega .
 \label{eq:elliptic-point-invariants}
\ee
The weight and real Fourier coefficients of \(H_p\) make \(\mathcal N_p\) a
real-analytic, reflection-even modular invariant. At \(p\),
\(\mathcal N_p=1\) and \(\nabla \mathcal N_p=0\) by \eqref{eq:stationarity}. Thus
\(\Delta h_p(p)=\Delta \mathcal N_p(p)=\Delta\log \mathcal N_p(p)=-k_H\), since
\(\log|H_p|\) is harmonic there and \(\Delta\log y=-1\).
At the other point \(H_p\) has a zero of order at least two, so \(h_p\)
vanishes through quadratic order. Hence \(h_i,h_\omega\) vary the
two Hessian traces independently at fixed values of \(G\).

The invariant \(W=y^{k_H}\operatorname{Re}(H_i\overline{H_\omega})\)
has a traceless quadratic term at \(i\). Indeed, \(H_i(i)\ne0\) and
\(H_\omega\) has a double zero there, giving
\(\operatorname{Re}(\beta_i\,\delta\tau^2)\) with \(\beta_i\ne0\).
Reflection makes \(\beta_i\) real, so \(W\) changes the difference of the
two curvatures. At \(\omega\), the triple zero of \(H_i\) makes the Hessian of
\(W\) vanish. Thus \(h_i\) and \(h_\omega\) set the two traces, while
\(W\) varies the difference of the curvatures at \(i\) with both
traces fixed. For \(N=1\), we also checked these curvature relations at both
points by numerical differentiation with \texttt{mpmath}.

Each \(H_p\) starts at \(q_\tau^N\), so every monomial in these deformations
has the form \(y^j q_\tau^r\overline{q_\tau}^{\,s}\) with \(j=k_H\) or \(2k_H\) and
\(r,s\ge N\). At charge \(k=r-s\), its exponential factor is
\(e^{-2\pi(r+s)y}\), with \(r+s=|k|+2\min(r,s)\ge |k|+2N\).
The change in the \(k\)th mode is therefore
\(O_k(y^{2k_H}e^{-2\pi(|k|+2N)y})\). This preserves the full
perturbative expansion in the zero mode and all terms at exponential
order \(e^{-2\pi|k|y}\) at each nonzero charge. Taking \(N>m\) also
preserves the terms through order \(e^{-2\pi(|k|+2m)y}\), the weight
for \(m\) additional unit instanton--anti-instanton pairs.

At fixed momenta, the threshold contribution to
\(B_8/(\sigma_4\mathcal F_0)\) is independent of \(\tau\) by
\eqref{eq:response-threshold}. For any two vacua \(\tau_1\) and
\(\tau_2\), this gives
\be
 \frac{B_8(\tau_1)}{\sigma_4\mathcal F_0(\tau_1)}
 -\frac{B_8(\tau_2)}{\sigma_4\mathcal F_0(\tau_2)}
 =
 \frac{G(\tau_1)}{\mathcal F_0(\tau_1)}
 -\frac{G(\tau_2)}{\mathcal F_0(\tau_2)} .
 \label{eq:d8-background-difference}
\ee
Changing \(\mu\) adds a constant to \(G/\mathcal F_0\), so both this
difference and the Hessian of \(G/\mathcal F_0\) are scale independent.
Adding the same deformation \(\delta G\)
at every \(\mu\) preserves the scale shift. At each symmetry point
\(p\), \(\delta G(p)=0\) and \(\nabla(\delta G)(p)=0\), so
\(\nabla_a\nabla_b(\delta G/\mathcal F_0)(p)=(\nabla_a\nabla_b\delta G)(p)/\mathcal F_0(p)\).
Since \(\mathcal F_0(p)>0\), the three curvatures of the normalized
coupling vary independently as well.

At \(\omega\), stationarity and \(\Delta\mathcal F_0=\tfrac34\mathcal F_0\)
give
\be
 \Delta\!\left(\frac{G}{\mathcal F_0}\right)(\omega)
 =\frac{\big[(\Delta-\tfrac34)G\big](\omega)}{\mathcal F_0(\omega)} .
 \label{eq:normalized-d8-curvature}
\ee
By the order-three symmetry, each Hessian eigenvalue of
\(G/\mathcal F_0\) in an orthonormal frame is half this Laplacian.
Adding \(\lambda_\omega h_\omega(\tau)\) to \(G(\tau)\), with
\(\lambda_\omega\in\mathbb R\), shifts this Laplacian by
\(-\lambda_\omega k_H/\mathcal F_0(\omega)\), so either sign is compatible
with the weak-coupling data and the prescribed values of \(G\) at
both elliptic points.

\phantomsection\addcontentsline{toc}{section}{References}
\bibliographystyle{JHEP}
\bibliography{references}
\end{document}